\pdfoutput=1
\documentclass[12pt,reqno]{amsart}
\usepackage[a4paper,margin=28mm]{geometry}
\usepackage[T1]{fontenc}
\usepackage{lmodern,mathtools,amssymb,mathrsfs,booktabs,tabularx,graphicx,microtype,needspace,placeins,xcolor}
\usepackage[hidelinks]{hyperref}
\AtBeginDocument{%
  \setlength{\abovedisplayskip}{6pt plus 2pt minus 2pt}%
  \setlength{\belowdisplayskip}{6pt plus 2pt minus 2pt}%
  \setlength{\abovedisplayshortskip}{2pt plus 2pt}%
  \setlength{\belowdisplayshortskip}{4pt plus 2pt minus 1pt}%
  \setlength{\jot}{4pt}%
  \setlength{\textfloatsep}{14pt plus 2pt minus 2pt}%
  \setlength{\intextsep}{12pt plus 2pt minus 2pt}%
}
\hypersetup{pdftitle={Parity-check constructions and subfield-degree tradeoffs for optimal codes with rank locality},pdfsubject={Locally repairable codes in the rank metric, subfield parity checks, and logarithmic extension degrees},pdfkeywords={Rank metric, locally repairable codes, rank locality, parity-check matrices, finite fields, decoding}}
\newtheorem{theorem}{Theorem}[section]
\newtheorem{proposition}[theorem]{Proposition}
\newtheorem{lemma}[theorem]{Lemma}
\newtheorem{corollary}[theorem]{Corollary}
\theoremstyle{definition}
\newtheorem{remark}[theorem]{Remark}

\title[Parity-check constructions for codes with rank locality]{Parity-check constructions and subfield-degree tradeoffs for optimal codes with rank locality}
\author{Xiaofeng Chen}
	\address{Sun Yat-Sen University, School of Mathematics, Guangzhou, 510275, P. R. China}
	\email{chenxf228@mail2.sysu.edu.cn}

\date{}

\begin{document}

\begin{abstract}
We construct and bound linear locally repairable codes of length $n = \ell R$ over $\mathbb{F}_{q^{m}}$, with rank measured over $\mathbb{F}_{q}$, partitioned into $\ell$ disjoint repair groups of size $R = r + \delta - 1$. Each repair group carries an $[R, r, \delta]$ maximum rank distance local code whose parity-check matrix is defined over a prescribed intermediate subfield $\mathbb{F}_{q^{b}}$ ($R \leqslant b \mid m$), and $c \geqslant 1$ global parity-check equations over $\mathbb{F}_{q^{m}}$ are imposed on the direct product of the local codes. For fixed $q, R, r, c$, we prove that the maximum number of repair groups attaining the Singleton-like bound for $(r, \delta)$-rank locality has order $m q^{b(R - r)}$ whenever $m/b > (R - r)\lfloor c/r\rfloor$, and we give deterministic polynomial-time constructions achieving this order. When local parity checks are unrestricted ($b = m$), the smallest admissible extension degree has order $\log_{q} n$ for every $1 \leqslant r < R$, with an exact second-order term for $1 \leqslant c < r$.

For $c = 1$, $R = b - 1$, and $r = b - 2$, we determine the exact maximum $\lfloor m/(b - 2)\rfloor$ whenever $b \geqslant 4$ is even and $m/b \geqslant b - 2$. For $R < b < 2R$ and $r \mid c$, we determine when the dual code can contain a $(d - 1) \times n$ Moore matrix on $\mathbb{F}_{q}$-linearly independent points, equivalently when the code can be embedded in a generalized Gabidulin code of the same length and minimum rank distance. We also present a polynomial-time syndrome decoder for $2 \leqslant r \leqslant R/2$ and report repair, syndrome, and systematic encoding timings for local parity checks over $\mathbb{F}_{256}$.
\end{abstract}

\maketitle
\raggedbottom

\section{Introduction}\label{sec:intro}

We study linear locally repairable codes (LRCs) over $\mathbb{F}_{q^{m}}$ with rank measured over $\mathbb{F}_{q}$, together with an intermediate subfield
\begin{equation}\label{eq:field-tower}
 \mathbb{F}_{q} \subseteq \mathbb{F}_{q^{b}} \subseteq \mathbb{F}_{q^{m}},
 \qquad R \leqslant b \mid m.
\end{equation}
The $n = \ell R$ coordinates are partitioned into $\ell \geqslant 2$ disjoint local repair groups $\Gamma_{1}, \ldots, \Gamma_{\ell}$ of size $R = r + \delta - 1$, where $1 \leqslant r < R$ and $\delta \geqslant 2$. On each group $\Gamma_{i}$ we prescribe an $[R, r, \delta]$ maximum rank distance (MRD) local code whose parity-check space has a basis over $\mathbb{F}_{q^{b}}$, and we impose $c \geqslant 1$ independent global parity-check equations over $\mathbb{F}_{q^{m}}$ on the direct product of these $\ell$ local codes. Throughout the paper we set
\[
 n = \ell R, \qquad k = \ell r - c, \qquad a = R - r = \delta - 1.
\]
For fixed $q, R, r, c$, let $\ell_{\max}(b, m)$ denote the largest number of repair groups $\ell$ for which such a code attains the Singleton-like bound $d^{*}$ for $(r, \delta)$-rank locality.

A binary example illustrates how the local subfield degree $b$ and the global redundancy $c$ interact. Take $q = 2$, $b = 8$, $m = 64$, $R = 7$, $r = 6$ ($\delta = 2$), and $\ell = 9$, so that $\mathbb{F}_{q^{b}} = \mathbb{F}_{256}$ and $\mathbb{F}_{q^{m}} = \mathbb{F}_{2^{64}}$. At dimension $k = 48$ ($c = 6$), the Singleton-like bound for $(6, 2)$-rank locality is $d^{*} = 9$. If all nine local parity-check vectors lie in $\mathbb{F}_{256}^{63}$, then restricting a code $\mathcal{C}$ to $\mathbb{F}_{256}^{63}$ turns each global parity check over $\mathbb{F}_{2^{64}}$ into at most $8$ linear equations over $\mathbb{F}_{256}$, giving
\begin{equation}\label{eq:intro-byte-obs}
 \dim_{\mathbb{F}_{256}}\bigl(\mathcal{C} \cap \mathbb{F}_{256}^{63}\bigr) \geqslant 63 - 9 - 6\cdot 8 = 6.
\end{equation}
Every nonzero codeword in $\mathcal{C} \cap \mathbb{F}_{256}^{63}$ has rank weight at most $8$ over $\mathbb{F}_{2}$, so no optimal $[63, 48, 9]$ code exists with all local parity checks over $\mathbb{F}_{256}$. At $k = 47$ ($c = 7$), however, even though the required minimum rank distance rises to $d^{*} = 10$, an optimal code does exist. On the evaluation vector $y \in \mathbb{F}_{2^{64}}^{63}$ constructed in Section~\ref{sec:subfield}, the nine local parity-check equations over $\mathbb{F}_{256}$ already span the rows $y$ and $y^{[8]}$ of a Moore matrix, where $x^{[i]} = x^{q^{i}}$. Appending the seven rows $y^{[1]}, \ldots, y^{[7]}$ completes a $9 \times 63$ Moore matrix in $\mathcal{C}^{\perp}$, guaranteeing $d_{R}(\mathcal{C}) \geqslant 10$. Corollary~\ref{cor:sharp} shows that every parity-check matrix of such a code requires at least $7$ rows outside $\mathbb{F}_{256}^{63}$. In an $\mathbb{F}_{256}$-basis of $\mathbb{F}_{2^{64}}$, each local parity check acts identically on the $8$ components over $\mathbb{F}_{256}$, which can be processed as bytes in software (Section~\ref{sec:bench}).

Kadhe et al.~\cite{kadhe} introduced locally repairable codes in the rank metric, proved the Singleton-like bound for $(r, \delta)$-rank locality, and gave an optimal construction using a Gabidulin outer code evaluated on $\mathbb{F}_{q}$-linearly independent bases of scaled copies of $\mathbb{F}_{q^{R}}$, which requires $R \mid m$. Bastioni, Darwish, and Micheli~\cite{bdm} constructed optimal rank-metric LRCs from torsion points of Drinfeld modules. In a companion paper we construct optimal codes as linearized evaluation subcodes on $n$ $\mathbb{F}_{q}$-independent points, which requires $n \leqslant m$. Here we fix only the coefficient subfield $\mathbb{F}_{q^{b}}$ of the local parity checks in \eqref{eq:field-tower} and determine how far $n$ can exceed $m$.

Our main asymptotic result in Section~\ref{sec:tradeoff} determines the order of $\ell_{\max}(b, m)$:
\begin{equation}\label{eq:intro-main-order}
 \ell_{\max}(b, m) = \Theta_{q, R, r, c}\bigl(m q^{ab}\bigr)
 \qquad \bigl(c \geqslant 1, \quad m/b > a\lfloor c/r\rfloor\bigr).
\end{equation}
When $d^{*} \leqslant b$, vectors in $\mathbb{F}_{q^{b}}^{n}$ can have rank weight $d^{*}$, so restricting $\mathcal{C}$ to $\mathbb{F}_{q^{b}}^{n}$ as in \eqref{eq:intro-byte-obs} no longer yields a contradiction. Instead we restrict every repair group to a common $\delta$-dimensional $\mathbb{F}_{q}$-subspace $T \subseteq \mathbb{F}_{q^{b}}$. Since $c \geqslant 1$ implies $d^{*} > \delta$, the global syndrome map must be $\mathbb{F}_{q}$-injective on this restricted product; averaging its $\mathbb{F}_{q}$-dimension over all $T$ yields $\ell_{\max}(b, m) = O(m q^{ab})$ for all $R \leqslant b \mid m$. For the matching lower bound, we count low-rank words in the direct product of local codes group by group according to the increase in rank $v$ contributed by each group. When $v \geqslant a$, fixing $R - v$ coordinates in the preceding span leaves $q^{m(v - a)}$ local completions; when $v < a$, the local parity-check equations admit at most one completion, and the probability that it is consistent produces the factor $q^{b(v - a)}$ in Lemma~\ref{lem:g-group-count}. The construction produces a $C \times n$ global parity-check matrix whose first $c$ rows yield an optimal code simultaneously for every $1 \leqslant c \leqslant C$. Table~\ref{tab:comparison} summarizes the three constructions developed in Sections~\ref{sec:subfield}--\ref{sec:log}.

\begin{table}[!htbp]
\centering\small
\caption{Local and global parity checks in the three constructions ($c = jr + s$, $0 \leqslant s < r$).}
\label{tab:comparison}
\begin{tabularx}{\linewidth}{@{}>{\raggedright\arraybackslash}p{.21\linewidth}
 >{\raggedright\arraybackslash}X >{\raggedright\arraybackslash}X >{\raggedright\arraybackslash}X@{}}
\toprule
 & Section~\ref{sec:subfield} & Section~\ref{sec:tradeoff} & Section~\ref{sec:log} \\
\midrule
Local parity checks & Same Moore matrix over $\mathbb{F}_{q^{b}}$ in each group & Moore matrices over $\mathbb{F}_{q^{b}}$, possibly distinct & Systematic local codes over $\mathbb{F}_{q^{m}}$ \\
Global parity checks & Missing Moore rows, or one row (Sec.~\ref{subsec:single-check}) & First $c$ rows of a $C \times n$ matrix & Moore matrix on information coordinates \\
Parameters & $n \leqslant m$, $s \geqslant j(b - R)$; also $m < n$ at $c = 1$ & $R \leqslant b \mid m$ (Theorem~\ref{thm:tradeoff}) & $2 \leqslant r \leqslant R/2$, fixed $c$, $m = O(\log n)$ \\
Decoding & Gabidulin decoder (Theorem~\ref{thm:subfield-checks}) & Subspace enumeration & Local and global syndrome decoding \\
\bottomrule
\end{tabularx}
\end{table}

At fixed $b$, the bound \eqref{eq:intro-main-order} shows that $\ell$ grows at most linearly in $m$. Setting $b = m$ removes the subfield restriction on the local parity checks. If $m_{\min}(\ell)$ denotes the smallest extension degree $m$ admitting $\ell$ repair groups, Corollary~\ref{cor:tradeoff-order} gives $m_{\min}(\ell) = \Theta(\log_{q}\ell)$ for every fixed $c \geqslant 1$ and every $1 \leqslant r < R$. When $1 \leqslant c < r$, the linear factor $m$ in $\ell_{\max}(m, m) = \Theta(m q^{am})$ refines this to
\[
 m_{\min}(\ell) = \frac{\log_{q}\ell - \log_{q}\log_{q}\ell}{a} + O_{q, R, r, c}(1).
\]
At $m = O(\log n)$, enumerating all $\tau$-dimensional $\mathbb{F}_{q}$-subspaces of $\mathbb{F}_{q^{m}}$ already decodes in time $\operatorname{poly}(n)$, but this search becomes exponential in $m$ when $m$ grows independently of $\ell$. For $2 \leqslant r \leqslant R/2$, Section~\ref{sec:log} constructs explicit algebraic codes that decode from their local and global syndromes in time $\operatorname{poly}(n, m)$.

Section~\ref{sec:subfield} also resolves two exact questions at small $b$ and $c$. First, in the $[63, 48, 9]$ example with local parity checks over $\mathbb{F}_{256}$, the right-hand side of \eqref{eq:intro-byte-obs} vanishes at $m = 72$, yet no multiple of $8$ allows $\mathcal{C}^{\perp}$ to contain an $8 \times 63$ Moore matrix on $\mathbb{F}_{2}$-independent points. Theorem~\ref{thm:moore-small-b} proves that for $R < b < 2R$ and $c = jr$ ($j \geqslant 1$), such a dual Moore matrix exists at $m \geqslant n$ if and only if $k = r$. Theorem~\ref{thm:moore-divisibility} shows that arbitrarily many repair groups admit one if and only if $R \mid b$, and Corollary~\ref{cor:non-gabidulin} produces optimal codes contained in no generalized Gabidulin code of the same length and minimum rank distance.

Second, when $c = 1$, optimal codes exist at extension degrees strictly below $n$. For $R = b - 1$, $r \geqslant 2$, and $\ell = \ell_{0}b + u$ with $u \in \{0, 1\}$, Corollary~\ref{cor:exact-one-check} determines the exact minimum extension degree
\[
 m_{\min} = b(\ell_{0}r + u),
\]
which produces a $[63, 53, 3]$ code over $\mathbb{F}_{2^{56}}$ at $b = 8$. When $r = b - 2$, Theorem~\ref{thm:hyperplane-exact} combines local Moore parity checks with maximum scattered subspaces to prove that
\[
 \ell_{\max}(b, m) = \left\lfloor\frac{m}{b - 2}\right\rfloor
\]
whenever $b \geqslant 4$ is even and $m/b \geqslant b - 2$. At $b = 8$, this yields optimal codes of length $70$ over $\mathbb{F}_{2^{64}}$ and length $147$ over $\mathbb{F}_{2^{128}}$.

The remainder of the paper is organized as follows. Section~\ref{sec:prelim} recalls the rank metric, the Singleton-like bound for $(r, \delta)$-rank locality, and matrix rank criteria. Section~\ref{sec:subfield} treats fixed-subfield Moore constructions, coefficient-field bounds, obstructions to containment in generalized Gabidulin codes, and exact extension degrees at $c = 1$. Section~\ref{sec:tradeoff} proves the general tradeoff \eqref{eq:intro-main-order} and its logarithmic consequences. Section~\ref{sec:log} develops the systematic local construction and its $\operatorname{poly}(n, m)$-time syndrome decoder. Section~\ref{sec:bench} reports implementation timings over $\mathbb{F}_{256}$, and Section~\ref{sec:conclusion} concludes with open problems.

\section{Rank distance and parity checks}\label{sec:prelim}

Let $q$ be a prime power and $m \geqslant 1$ an integer. Let $\sigma(x) = x^{q}$ denote the Frobenius automorphism of $\mathbb{F}_{q^{m}}$ over $\mathbb{F}_{q}$, and for $i \in \mathbb{Z}$ write $x^{[i]} = \sigma^{i}(x)$, applied entrywise to vectors and matrices. The \emph{rank weight} of a vector $x = (x_{1}, \ldots, x_{n}) \in \mathbb{F}_{q^{m}}^{n}$ over $\mathbb{F}_{q}$ is
\[
 \operatorname{wt}_{R}(x) = \dim_{\mathbb{F}_{q}}\operatorname{span}_{\mathbb{F}_{q}}\{x_{1}, \ldots, x_{n}\},
\]
and the \emph{rank distance} between $x, y \in \mathbb{F}_{q^{m}}^{n}$ is $d_{R}(x, y) = \operatorname{wt}_{R}(x - y)$. For a nonzero $\mathbb{F}_{q^{m}}$-linear code $\mathcal{C} \subseteq \mathbb{F}_{q^{m}}^{n}$ of dimension $k$, its minimum rank distance is $d_{R}(\mathcal{C}) = \min_{0 \neq x \in \mathcal{C}} \operatorname{wt}_{R}(x)$.

We fix integers $\ell \geqslant 2$, $r \geqslant 1$, and $\delta \geqslant 2$, and set $R = r + \delta - 1$ and $a = R - r = \delta - 1$. Partition $\{1, \ldots, n\}$ ($n = \ell R$) into $\ell$ disjoint local repair groups $\Gamma_{1}, \ldots, \Gamma_{\ell}$ of size $R$. Following \cite{kadhe,bdm}, an $\mathbb{F}_{q^{m}}$-linear code $\mathcal{C} \subseteq \mathbb{F}_{q^{m}}^{n}$ has \emph{$(r, \delta)$-rank locality} with respect to $\Gamma_{1}, \ldots, \Gamma_{\ell}$ if for each $1 \leqslant i \leqslant \ell$, the punctured local code $\mathcal{C}_{i} = \mathcal{C}|_{\Gamma_{i}} \subseteq \mathbb{F}_{q^{m}}^{R}$ satisfies
\[
 \dim_{\mathbb{F}_{q^{m}}}(\mathcal{C}_{i}) \leqslant r, \qquad d_{R}(\mathcal{C}_{i}) \geqslant \delta.
\]
Note that $d_{R}(\mathcal{C}_{i}) \geqslant \delta$ already forces $\dim_{\mathbb{F}_{q^{m}}}(\mathcal{C}_{i}) \leqslant r$: two local codewords agreeing on $r$ coordinates differ on at most $a < \delta$ positions and therefore coincide. In particular, $k = \dim_{\mathbb{F}_{q^{m}}}(\mathcal{C}) \leqslant \ell r$.

Write the Euclidean divisions of $k$ and the global redundancy $c = \ell r - k$ by $r$ as
\[
 k = tr + u \quad (0 \leqslant t < \ell, \ 1 \leqslant u \leqslant r), \qquad
 c = \ell r - k = jr + s \quad (0 \leqslant s < r),
\]
so that $\lceil k/r\rceil - 1 = t$ and $j = \ell - t - 1$. Setting $t$ complete repair groups to zero imposes at most $tr$ linear conditions on $\mathcal{C}$, and prescribing $u - 1$ further zero coordinates leaves a nonzero codeword supported on the remaining $n - tR - u + 1$ positions. This gives the Singleton-like bound for $(r, \delta)$-rank locality \cite{kadhe}:
\begin{equation}\label{eq:bound}
 d_{R}(\mathcal{C}) \leqslant d^{*}
 := n - k + 1 - \left(\left\lceil\frac{k}{r}\right\rceil - 1\right)(\delta - 1)
 = n - tR - u + 1 = c + (j + 1)a + 1.
\end{equation}
We call $\mathcal{C}$ \emph{optimal} if $d_{R}(\mathcal{C}) = d^{*}$, and we set $w = d^{*} - 1$. The bound \eqref{eq:bound} holds regardless of whether $m \geqslant n$ or $m < n$. Whenever $\mathcal{C}$ is optimal and $k > r$, we have $t \geqslant 1$; if some local code $\mathcal{C}_{i}$ had dimension strictly less than $r$, placing $\Gamma_{i}$ among the $t$ zero groups would save at least one linear condition and allow an extra zero coordinate, contradicting $d_{R}(\mathcal{C}) = d^{*}$. Hence every local code $\mathcal{C}_{i}$ has dimension $r$ and is an $[R, r, \delta]$ MRD code.

Expanding the entries of $x \in \mathbb{F}_{q^{m}}^{n}$ in an $\mathbb{F}_{q}$-basis of $\mathbb{F}_{q^{m}}$ produces an $m \times n$ matrix over $\mathbb{F}_{q}$. Its row space in $\mathbb{F}_{q}^{n}$ is the \emph{rank support} of $x$, of $\mathbb{F}_{q}$-dimension $\operatorname{wt}_{R}(x)$. For an $\mathbb{F}_{q}$-subspace $W \subseteq \mathbb{F}_{q}^{n}$, a vector $x \in \mathbb{F}_{q^{m}}^{n}$ lies in $W \otimes_{\mathbb{F}_{q}} \mathbb{F}_{q^{m}}$ if and only if $W$ contains the rank support of $x$.

\begin{lemma}\label{lem:check-test}
Let $1 \leqslant d \leqslant n$ and $H \in \mathbb{F}_{q^{m}}^{(n - k)\times n}$. The code $\ker H$ has minimum rank distance at least $d$ if and only if
\begin{equation}\label{eq:check-test}
 \operatorname{rank}_{\mathbb{F}_{q^{m}}}(HB) = d - 1
 \qquad \text{for every rank-}(d - 1)\text{ matrix } B \in \mathbb{F}_{q}^{n\times(d - 1)}.
\end{equation}
\end{lemma}

\begin{proof}
A column vector $x \in \mathbb{F}_{q^{m}}^{n}$ satisfies $\operatorname{wt}_{R}(x) \leqslant d - 1$ if and only if $x = Bz$ for some matrix $B \in \mathbb{F}_{q}^{n\times(d - 1)}$ of rank $d - 1$ and some $z \in \mathbb{F}_{q^{m}}^{d - 1}$. Since $B$ has full column rank over $\mathbb{F}_{q^{m}}$, we have $x \neq 0$ if and only if $z \neq 0$. Writing $Hx = HBz$ gives \eqref{eq:check-test}.
\end{proof}

For a vector $x = (x_{1}, \ldots, x_{N}) \in \mathbb{F}_{q^{m}}^{N}$, let
\[
 M_{s}(x) = \begin{pmatrix}
 x_{1} & \cdots & x_{N} \\
 x_{1}^{[1]} & \cdots & x_{N}^{[1]} \\
 \vdots & \ddots & \vdots \\
 x_{1}^{[s - 1]} & \cdots & x_{N}^{[s - 1]}
 \end{pmatrix} \in \mathbb{F}_{q^{m}}^{s\times N}
\]
denote the $s \times N$ Moore matrix of $x$. When the entries of $x$ are $\mathbb{F}_{q}$-linearly independent and $B \in \mathbb{F}_{q}^{N\times s}$ has rank $s$, the product
\begin{equation}\label{eq:moore-prod}
 M_{s}(x)B = M_{s}(xB)
\end{equation}
is nonsingular, because any nontrivial $\mathbb{F}_{q^{m}}$-linear relation among its rows yields a nonzero linearized polynomial of $q$-degree at most $s - 1$ vanishing on the $s$-dimensional $\mathbb{F}_{q}$-span of $xB$ \cite{gab}. For an $\mathbb{F}_{q}$-independent tuple $x \in \mathbb{F}_{q^{m}}^{n}$, let $\mathcal{G}_{s}(x) = \operatorname{row}_{\mathbb{F}_{q^{m}}}(M_{s}(x))$ be the $[n, s, n - s + 1]$ Gabidulin code generated by $M_{s}(x)$. By Lemma~\ref{lem:check-test} and \eqref{eq:moore-prod}, if $\mathcal{G}_{w}(x) \subseteq \mathcal{C}^{\perp}$, then $d_{R}(\mathcal{C}) \geqslant w + 1$.

Throughout, duality is taken with respect to the standard $\mathbb{F}_{q^{m}}$-bilinear inner product $\langle u, v\rangle = \sum_{l = 1}^{N} u_{l}v_{l}$ on $\mathbb{F}_{q^{m}}^{N}$. If $G \in \mathbb{F}_{q^{m}}^{s\times N}$ generates an $[N, s, N - s + 1]$ MRD code ($0 < s < N$), then $GA$ is nonsingular for every rank-$s$ matrix $A \in \mathbb{F}_{q}^{N\times s}$, since a nonzero vector in the left kernel of $GA$ would give a nonzero codeword orthogonal to the column space of $A$ and hence of rank weight at most $N - s$. By Lemma~\ref{lem:check-test}, the dual code is $[N, N - s, s + 1]$ MRD. In particular, $\mathcal{G}_{n - i}(x)^{\perp}$ is an $[n, i, n - i + 1]$ MRD code.

\begin{lemma}\label{lem:local-product}
Let $\mathcal{C}_{\mathrm{loc}} = \prod_{i = 1}^{\ell} \mathcal{C}_{i} \subseteq \mathbb{F}_{q^{m}}^{n}$ be the direct product of $[R, r, a + 1]$ MRD local codes $\mathcal{C}_{i}$, and let $W \subseteq \mathbb{F}_{q}^{n}$ have $\mathbb{F}_{q}$-dimension $v$. If $d_{0} = \dim_{\mathbb{F}_{q^{m}}}\bigl(\mathcal{C}_{\mathrm{loc}} \cap (W \otimes_{\mathbb{F}_{q}} \mathbb{F}_{q^{m}})\bigr)$, then
\begin{equation}\label{eq:local-prod-bound}
 v \geqslant d_{0} + a\lceil d_{0}/r\rceil.
\end{equation}
The same inequality holds over a rational function field over $\mathbb{F}_{q^{m}}$ whenever the local generator matrices satisfy the MRD rank criterion over $\mathbb{F}_{q}$.
\end{lemma}

\begin{proof}
For any subspace $U$ of $\mathbb{F}_{q}^{n}$ or $\mathbb{F}_{q^{m}}^{n}$, let $U^{(i)}$ consist of the vectors in $U$ vanishing on $\Gamma_{1}, \ldots, \Gamma_{i - 1}$, so that projection onto $\Gamma_{i}$ has kernel $U^{(i + 1)}$. Let $v_{i}$ be the $\mathbb{F}_{q}$-dimension of the projection of $W^{(i)}$ onto $\Gamma_{i}$, and let $b_{i}$ be the $\mathbb{F}_{q^{m}}$-dimension of the projection of $\bigl(\mathcal{C}_{\mathrm{loc}} \cap (W \otimes_{\mathbb{F}_{q}} \mathbb{F}_{q^{m}})\bigr)^{(i)}$ onto $\Gamma_{i}$. Summing along the filtration gives
\begin{equation}\label{eq:filt-sums}
 \sum_{i = 1}^{\ell} v_{i} = v, \qquad \sum_{i = 1}^{\ell} b_{i} = d_{0}.
\end{equation}
The $i$-th projection of $\bigl(\mathcal{C}_{\mathrm{loc}} \cap (W \otimes_{\mathbb{F}_{q}} \mathbb{F}_{q^{m}})\bigr)^{(i)}$ lies in $\mathcal{C}_{i}$ and satisfies $R - v_{i}$ independent $\mathbb{F}_{q}$-linear equations. By the MRD property of $\mathcal{C}_{i}$, these equations impose $\min(r, R - v_{i})$ independent linear conditions on $\mathcal{C}_{i}$, so
\[
 b_{i} \leqslant r - \min(r, R - v_{i}) = \max(0, v_{i} - a).
\]
In particular, every index with $b_{i} > 0$ satisfies $v_{i} \geqslant b_{i} + a$. Since $b_{i} \leqslant r$ for each $i$, at least $\lceil d_{0}/r\rceil$ indices satisfy $b_{i} > 0$. Summing over $i$ in \eqref{eq:filt-sums} establishes \eqref{eq:local-prod-bound}, and the same rank count holds over a rational function field.
\end{proof}

\section{Local parity checks over a prescribed subfield}\label{sec:subfield}

Let $\mathbb{F}_{q} \subseteq \mathbb{F}_{q^{b}} \subseteq \mathbb{F}_{q^{m}}$ with $R \leqslant b \mid m$, and set $h = m/b$. A local $[R, r, \delta]$ MRD code $\mathcal{C}_{i} \subseteq \mathbb{F}_{q^{m}}^{R}$ is \emph{defined over $\mathbb{F}_{q^{b}}$} if its parity-check space $\mathcal{C}_{i}^{\perp}$ has a basis in $\mathbb{F}_{q^{b}}^{R}$, equivalently $\mathcal{C}_{i} = \mathcal{L}_{i} \otimes_{\mathbb{F}_{q^{b}}} \mathbb{F}_{q^{m}}$ for an $[R, r, \delta]$ MRD code $\mathcal{L}_{i} \subseteq \mathbb{F}_{q^{b}}^{R}$. In any $\mathbb{F}_{q^{b}}$-basis of $\mathbb{F}_{q^{m}}$, multiplication by an element of $\mathbb{F}_{q^{b}}$ acts independently on each of the $h$ coordinates.

\subsection{Choosing the evaluation points}\label{subsec:segments}

Write $\mathbb{F}_{q^{b}} = \mathbb{F}_{q}(\alpha)$. If $\beta_{1}, \ldots, \beta_{h}$ form an $\mathbb{F}_{q^{b}}$-basis of $\mathbb{F}_{q^{m}}$, then the $h$ tuples $\beta_{i}(1, \alpha, \ldots, \alpha^{R - 1})$ span only $hR$ of the $m$ dimensions of $\mathbb{F}_{q^{m}}$ over $\mathbb{F}_{q}$. For example, when $b = h = 8$ and $R = 7$, eight dimensions remain unused, enough to accommodate a ninth repair group if seven of them can be arranged in the form $\beta_{9}(1, \alpha, \ldots, \alpha^{6})$.

\Needspace{8\baselineskip}
\begin{lemma}\label{lem:segments}
Assume $m \geqslant R$ and $\mathbb{F}_{q^{b}} = \mathbb{F}_{q}(\alpha)$. There exist $\lfloor m/R\rfloor$ elements $\beta_{i} \in \mathbb{F}_{q^{m}}$ such that the $\lfloor m/R\rfloor R$ elements
\[
 \beta_{i}\alpha^{v} \qquad (1 \leqslant i \leqslant \lfloor m/R\rfloor, \ 0 \leqslant v < R)
\]
are linearly independent over $\mathbb{F}_{q}$. Given presentations of $\mathbb{F}_{q^{m}}$ and $\mathbb{F}_{q^{b}}$, they can be computed deterministically in $\operatorname{poly}(m)$ operations over $\mathbb{F}_{q}$.
\end{lemma}

\begin{proof}
Let $T$ denote multiplication by $\alpha$ on $\mathbb{F}_{q^{m}}$. Each member $x$ of an $\mathbb{F}_{q^{b}}$-basis of $\mathbb{F}_{q^{m}}$ yields a list $x, Tx, \ldots, T^{b - 1}x$, and together these $h$ lists form an $\mathbb{F}_{q}$-basis of $\mathbb{F}_{q^{m}}$.

We show how to modify two list lengths from $A, B$ to $A - 1, B + 1$ whenever $A > R > B$. Denote their initial vectors by $x$ and $y$, taking $y = 0$ if the second list is empty. Delete $T^{A - 1}x$ and let $U$ be the $\mathbb{F}_{q}$-span of the remaining $m - 1$ basis vectors. If $T^{B}y \notin U$, append $T^{B}y$ to the second list. If $T^{B}y \in U$, replace its initial vector by
\[
 y' = y + T^{A - B - 1}x.
\]
For $0 \leqslant i < B$, the difference $T^{i}y' - T^{i}y = T^{A - B - 1 + i}x$ lies in the truncated first list, since $A - B - 1 + i \leqslant A - 2$. Replacing $T^{i}y$ by $T^{i}y'$ for $0 \leqslant i < B$ therefore preserves the span $U$. Moreover,
\[
 T^{B}y' = T^{B}y + T^{A - 1}x \notin U,
\]
so appending $T^{B}y'$ completes a basis of $\mathbb{F}_{q^{m}}$.

Write $m = d_{1}R + u$ with $0 \leqslant u < R$. Adjoin $d_{1} - h$ empty lists and, if $u > 0$, one additional empty list. Repeatedly transfer vectors from lists of length greater than $R$ to fill the first $d_{1} - h$ new lists to length $R$ and the last, if present, to length $u$. Exactly $h(b - R) = (d_{1} - h)R + u$ transfers are needed, each requiring one hyperplane membership test over $\mathbb{F}_{q}$. The initial vectors of the resulting $d_{1}$ lists of length $R$ give the desired $\beta_{i}$.
\end{proof}

For related basis decompositions under iterates of a linear operator, see~\cite{aggram}. To find a generator $\alpha$ of $\mathbb{F}_{q^{b}}/\mathbb{F}_{q}$ deterministically, choose for each prime $p_{0} \mid b$ with $p_{0}^{e} \Vert b$ an element of
\[
 \ker(\sigma^{p_{0}^{e}} - 1) \setminus \ker(\sigma^{p_{0}^{e - 1}} - 1).
\]
Their sum generates $\mathbb{F}_{q^{b}}$ over $\mathbb{F}_{q}$, because the maximal subfield of degree $b/p_{0}$ contains every summand except the one chosen for $p_{0}$.

\subsection{The parity-check matrix and its syndromes}\label{subsec:subfield-checks}

\Needspace{10\baselineskip}
\begin{theorem}\label{thm:subfield-checks}
Let $R \leqslant b \mid m$, $m \geqslant n = \ell R$, and $1 \leqslant k \leqslant \ell r$. Write $c = \ell r - k = jr + s$ with $0 \leqslant s < r$. If
\begin{equation}\label{eq:check-condition}
 s \geqslant j(b - R),
\end{equation}
then there is a deterministic optimal $[n, k, d^{*}]$ code over $\mathbb{F}_{q^{m}}$ with $(r, \delta)$-rank locality, defined by $a$ local parity checks in each repair group and $c$ global parity checks. The same $a \times R$ Moore matrix over $\mathbb{F}_{q^{b}}$ defines the local parity checks in every group, and for fixed $r$ the evaluation vector and local parity-check matrix work simultaneously for all dimensions $k$ satisfying \eqref{eq:check-condition}.
\end{theorem}

\begin{proof}
Take $\beta_{1}, \ldots, \beta_{\ell} \in \mathbb{F}_{q^{m}}$ from Lemma~\ref{lem:segments}, and set
\begin{gather*}
 z = (1, \alpha, \ldots, \alpha^{R - 1}) \in \mathbb{F}_{q^{b}}^{R}, \qquad
 y = (\beta_{1} z \mid \cdots \mid \beta_{\ell} z) \in \mathbb{F}_{q^{m}}^{n}, \\
 H_{\mathrm{loc}} = \operatorname{diag}\bigl(M_{a}(z), \ldots, M_{a}(z)\bigr).
\end{gather*}
Each diagonal block $M_{a}(z)$ is the parity-check matrix of an $[R, r, \delta]$ Gabidulin code over $\mathbb{F}_{q^{b}}$. Since $z^{[b]} = z$, the restriction of $y^{[e]}$ to $\Gamma_{i}$ equals $\beta_{i}^{[e]} z^{[e \bmod b]}$. Consequently, $y^{[e]} \in \operatorname{row}_{\mathbb{F}_{q^{m}}}(H_{\mathrm{loc}})$ whenever $e \bmod b < a$.

From \eqref{eq:bound} we have
\[
 w = c + (j + 1)a = jb + a + s - j(b - R),
\]
where $0 \leqslant s - j(b - R) < r$ by \eqref{eq:check-condition}. The exponents $e \in \{0, \ldots, w - 1\}$ with $e \bmod b < a$ are therefore $vb + \rho$ for $0 \leqslant v \leqslant j$ and $0 \leqslant \rho < a$. Put
\[
 \mathcal{I} = \{0 \leqslant e < w : e \bmod b \geqslant a\}, \qquad
 H = \begin{pmatrix} H_{\mathrm{loc}} \\ (y^{[e]})_{e \in \mathcal{I}} \end{pmatrix}.
\]
Then $|\mathcal{I}| = w - (j + 1)a = c$, so $H$ has $\ell a + c = n - k$ rows and $\dim_{\mathbb{F}_{q^{m}}}(\ker H) \geqslant k$. Since $\operatorname{row}_{\mathbb{F}_{q^{m}}}(M_{w}(y)) \subseteq \operatorname{row}_{\mathbb{F}_{q^{m}}}(H)$, Lemma~\ref{lem:check-test} and \eqref{eq:moore-prod} give $d_{R}(\ker H) \geqslant w + 1 = d^{*}$. Because the right-hand side of \eqref{eq:bound} is strictly decreasing in $k$ on $[k, \ell r]$, equality holds in both dimension and minimum rank distance.
\end{proof}

At $R = 7$, $r = 6$, $b = 8$, and $c = 7$ ($w = 9$), the local parity-check matrix $H_{\mathrm{loc}}$ already spans $y$ and $y^{[8]}$, leaving $\mathcal{I} = \{1, \ldots, 7\}$. When $b = R$, condition \eqref{eq:check-condition} holds for all $k$, recovering the parameters of \cite{kadhe}. For a received vector $x = (x_{i, v})$, the syndrome of row $y^{[e]}$ is
\[
 S_{e} = \sum_{i = 1}^{\ell} \beta_{i}^{[e]} P_{i, e \bmod b}, \qquad
 P_{i, \rho} = \sum_{v = 0}^{R - 1} (\alpha^{v})^{[\rho]} x_{i, v}.
\]
At most $b - a$ distinct residues occur in $\mathcal{I}$, so the partial sums $P_{i, \rho}$ are reused across exponents whenever $c > b - a$ (for instance, $e = 1$ and $e = 9$ when $b = 8$). Beyond the $\mathbb{F}_{q^{b}}$-linear inner products $P_{i, \rho}$, computing all $c$ global syndromes uses at most $\ell c$ multiplications in $\mathbb{F}_{q^{m}}$.

\subsection{Local erasure recovery}\label{subsec:local-repair}

Suppose that $s_{0} \leqslant a$ coordinates in a repair group are erased. Let $I$ and $J$ denote the erased and surviving coordinate indices within the group, and partition the first $s_{0}$ rows of $M_{a}(z)$ into the corresponding column blocks $H_{I}$ and $H_{J}$. The $s_{0} \times s_{0}$ Moore matrix $H_{I}$ is nonsingular, so
\[
 H_{I} x_{I} + H_{J} x_{J} = 0, \qquad x_{I} = - H_{I}^{-1} H_{J} x_{J}.
\]
For a given erasure pattern within a group, the same recovery matrix $- H_{I}^{-1} H_{J}$ over $\mathbb{F}_{q^{b}}$ applies to every repair group. Applying it independently to the $h$ coordinates in an $\mathbb{F}_{q^{b}}$-basis of $\mathbb{F}_{q^{m}}$ costs at most $h s_{0}(R - s_{0})$ multiplications in $\mathbb{F}_{q^{b}}$.

\subsection{Bounds on the coefficient subfield}\label{subsec:field-bounds}

\Needspace{10\baselineskip}
\begin{proposition}\label{prop:subfield-bound}
Let $\mathcal{C} \subseteq \mathbb{F}_{q^{m}}^{n}$ be an $[n, k, d]$ rank-metric code with $k < n$. Let $\mathbb{F}_{q^{b}} \subset \mathbb{F}_{q^{m}}$ be a proper subfield with $h = m/b > 1$, and let $g$ be the minimum number of rows outside $\mathbb{F}_{q^{b}}^{n}$ among all full-row-rank parity-check matrices of $\mathcal{C}$. Then for every $1 \leqslant v < h$,
\begin{equation}\label{eq:field-row-bound}
 (h - v)g \geqslant vk - \left\lfloor\frac{\max(n, bv)\max\{0, \min(n, bv) - d + 1\}}{b}\right\rfloor.
\end{equation}
In particular, $(h - v)g \geqslant vk$ whenever $bv < d$. Furthermore, if $\mathcal{C}$ admits a generator matrix over a subfield $\mathbb{F}_{q^{b'}} \subseteq \mathbb{F}_{q^{m}}$, then
\begin{equation}\label{eq:gen-deg-bound}
 b' \geqslant \left\lceil\frac{n(d - 1)}{n - k}\right\rceil.
\end{equation}
\end{proposition}

\begin{proof}
Fix a parity-check matrix of $\mathcal{C}$ attaining $g$, choose a $v$-dimensional $\mathbb{F}_{q^{b}}$-subspace $S \subseteq \mathbb{F}_{q^{m}}$, and restrict $\mathcal{C}$ to $S^{n}$. Each of the $n - k - g$ parity-check rows over $\mathbb{F}_{q^{b}}$ imposes $v$ linear equations over $\mathbb{F}_{q^{b}}$, whereas each remaining row imposes at most $h$ linear equations over $\mathbb{F}_{q^{b}}$. Therefore
\[
 \dim_{\mathbb{F}_{q^{b}}}\bigl(\mathcal{C} \cap S^{n}\bigr) \geqslant vn - v(n - k - g) - hg = vk - (h - v)g.
\]
Expanding entries over $\mathbb{F}_{q}$ identifies $\mathcal{C} \cap S^{n}$ with an $\mathbb{F}_{q}$-linear code of $(bv)\times n$ matrices of minimum rank at least $d$. It is zero when $bv < d$; otherwise the Singleton bound for rectangular matrix codes \cite{delsarte} caps its $\mathbb{F}_{q}$-dimension at $\max(n, bv)(\min(n, bv) - d + 1)$. Dividing by $b$ yields \eqref{eq:field-row-bound}.

A generator matrix over $\mathbb{F}_{q^{b'}}$ yields an $\mathbb{F}_{q}$-linear code of $b'\times n$ matrices of $\mathbb{F}_{q}$-dimension $b'k$ and minimum rank at least $d$. Since $k > 0$, we must have $b' \geqslant d$; deleting $d - 1$ rows gives $b'k \leqslant n(b' - d + 1)$, which is \eqref{eq:gen-deg-bound}.
\end{proof}

In an optimal code with $(r, \delta)$-rank locality and $k > r$, every local code is $[R, r, \delta]$ MRD, so defining its parity-check space over $\mathbb{F}_{q^{b}}$ requires $b \geqslant R$ and $k/n \leqslant r/R \leqslant 1 - (\delta - 1)/b$.

\Needspace{8\baselineskip}
\begin{corollary}\label{cor:sharp}
Let $b \geqslant 4$, $2 \leqslant r \leqslant b - 2$, and $L \geqslant 1$, and set
\[
 R = b - 1, \qquad \ell = bL + 1, \qquad n = \ell R, \qquad m = n + 1, \qquad k = rbL - 1.
\]
There exists an optimal $[n, k, 2b - r]$ code over $\mathbb{F}_{q^{m}}$ with $(r, \delta)$-rank locality and common local parity checks over $\mathbb{F}_{q^{b}}$. Among all codes with these parameters and all their parity-check matrices, the minimum number of rows outside $\mathbb{F}_{q^{b}}^{n}$ is $r + 1$.
\end{corollary}

\begin{proof}
Here $c = r + 1$, $j = s = 1$, and $b - R = 1$, so Theorem~\ref{thm:subfield-checks} gives an optimal code with $r + 1$ parity-check rows outside $\mathbb{F}_{q^{b}}^{n}$. Since $d^{*} = 2b - r > b$ and $h - 1 = (b - 1)L$, applying \eqref{eq:field-row-bound} at $v = 1$ yields
\[
 g \geqslant \left\lceil\frac{rbL - 1}{(b - 1)L}\right\rceil = r + 1,
\]
because $0 < rL - 1 < (b - 1)L$.
\end{proof}

At $q = 2$, $b = 8$, $r = 6$, and $L = 1$, Corollary~\ref{cor:sharp} gives an optimal $[63, 47, 10]$ code over $\mathbb{F}_{2^{64}}$ with seven parity-check rows outside $\mathbb{F}_{256}^{63}$. By \eqref{eq:gen-deg-bound}, any generator matrix of this code requires extension degree at least $\lceil 63\cdot 9/16\rceil = 36$, larger than every proper subfield of $\mathbb{F}_{2^{64}}$.

\subsection{Containment in generalized Gabidulin codes}\label{subsec:moore-obstruction}

At $R = 7$, $b = 8$, and $c = r = 6$, minimum rank distance $9$ requires $8$ consecutive Frobenius powers $0, \ldots, 7$ in a dual Moore matrix, of which Theorem~\ref{thm:subfield-checks} absorbs only exponent $0$ into the local parity checks. We now determine when $\mathcal{C}^{\perp}$ can contain a $(d^{*} - 1) \times n$ Moore matrix on $\mathbb{F}_{q}$-linearly independent points, allowing arbitrary local MRD codes defined over $\mathbb{F}_{q^{b}}$ and any generator $\tau$ of $\operatorname{Gal}(\mathbb{F}_{q^{m}}/\mathbb{F}_{q})$.

For $y \in \mathbb{F}_{q^{m}}^{N}$, let $M_{s}^{\tau}(y) \in \mathbb{F}_{q^{m}}^{s\times N}$ be the generalized Moore matrix with rows $y, \tau(y), \ldots, \tau^{s - 1}(y)$. Any nonzero $\tau$-linearized polynomial $A = \sum_{e = 0}^{u} c_{e}\tau^{e}$ of $\tau$-degree $u < m$ satisfies $\dim_{\mathbb{F}_{q}}(\ker A) \leqslant u$: if $A(v) = 0$ for some $v \neq 0$, then $A(vX) = \sum_{e} d_{e}\tau^{e}(X)$ has $\sum_{e} d_{e} = 0$, factors on the right through $\tau - 1$ (whose kernel is $\mathbb{F}_{q}$), and induction applies. Hence $M_{s}^{\tau}(y)B = M_{s}^{\tau}(yB)$ is nonsingular whenever the entries of $y$ are $\mathbb{F}_{q}$-independent and $B \in \mathbb{F}_{q}^{N\times s}$ has rank $s$.

Let $\mathcal{C} \subseteq \prod_{i = 1}^{\ell} \mathcal{C}_{i}$ have $[R, r, \delta]$ local MRD codes $\mathcal{C}_{i}$ defined over $\mathbb{F}_{q^{b}}$ and $c = jr$ global parity checks ($1 \leqslant j < \ell$, $k = (\ell - j)r$, $w = jR + a$), and suppose
\begin{equation}\label{eq:moore-cert}
 \operatorname{row}_{\mathbb{F}_{q^{m}}}\bigl(M_{w}^{\tau}(y)\bigr) \subseteq \mathcal{C}^{\perp}, \qquad
 \dim_{\mathbb{F}_{q}}\operatorname{span}_{\mathbb{F}_{q}}\{y_{1}, \ldots, y_{n}\} = n.
\end{equation}
The argument proceeds in three steps: we first puncture $j - 1$ repair groups to reduce to $c = r$ (Lemma~\ref{lem:puncture-reduce}), then show that every local generator matrix must be a scalar multiple of a generalized Moore matrix over $\mathbb{F}_{q^{b}}$ (Lemma~\ref{lem:two-group-moore}), and finally bound $\ell$ using trace maps and linearized-polynomial kernels (Proposition~\ref{prop:trace-obstruction} and Lemma~\ref{lem:type-cap}).

\begin{lemma}\label{lem:puncture-reduce}
Puncturing $j - 1$ complete repair groups from a code satisfying \eqref{eq:moore-cert} yields a code of the same dimension $k$ with $r$ global parity checks, the same remaining local codes defined over $\mathbb{F}_{q^{b}}$, and \eqref{eq:moore-cert} at $w' = 2R - r$.
\end{lemma}

\begin{proof}
Set $t_{0} = (j - 1)R$. Since $t_{0} < d_{R}(\mathcal{C})$, puncturing is injective and leaves codimension $(\ell - j + 1)r - k = r$ in the direct product of the remaining local codes. Let $A$ be the monic $\tau$-linearized polynomial of $\tau$-degree $t_{0}$ vanishing on the $t_{0}$ removed entries of $y$ (with $A = \mathrm{id}$ if $t_{0} = 0$). By the kernel dimension bound,
\[
 \ker A = \operatorname{span}_{\mathbb{F}_{q}}\{y_{l} : l \text{ removed}\},
\]
so the remaining entries of $A(y)$ are linearly independent over $\mathbb{F}_{q}$. For $0 \leqslant u < w - t_{0} = 2R - r$, the vector $(\tau^{u}A)(y) \in \mathcal{C}^{\perp}$ vanishes on the punctured groups and restricts to the $w'$ rows of a generalized Moore matrix on the remaining coordinates.
\end{proof}

We replace $\mathcal{C}$ by this punctured code and again write $\ell$ for its number of repair groups, so $c = r$ and $w = 2R - r$. A nonzero codeword supported on a single group has rank weight at most $R < w + 1$. Each single-group global syndrome map $\mathcal{C}_{i} \to \mathbb{F}_{q^{m}}^{r}$ is therefore an isomorphism. Writing $u \mapsto uG_{i}$ for its inverse gives
\begin{equation}\label{eq:zero-sum}
 \mathcal{C} = \Bigl\{(u_{1}G_{1}, \ldots, u_{\ell}G_{\ell}) : u_{i} \in \mathbb{F}_{q^{m}}^{r}, \ \sum_{i = 1}^{\ell} u_{i} = 0\Bigr\}.
\end{equation}

\begin{lemma}\label{lem:two-group-moore}
After a common invertible row operation on all $G_{i}$ in \eqref{eq:zero-sum}, there exist vectors $v_{i} = \lambda_{i} z_{i}$ with $\lambda_{i} \in \mathbb{F}_{q^{m}}^{\times}$ and $z_{i} \in \mathbb{F}_{q^{b}}^{R}$ such that $G_{i} = M_{r}^{\tau}(v_{i})$ for $1 \leqslant i \leqslant \ell$ and $\operatorname{rank}_{\mathbb{F}_{q}}(v_{i}, v_{j}) = 2R$ for all $i \neq j$.
\end{lemma}

\begin{proof}
Shorten \eqref{eq:zero-sum} to repair groups $i$ and $j$. The resulting code has generator matrix $[G_{i} \mid - G_{j}]$ of dimension $r = 2R - w$ and therefore equals $\ker M_{w}^{\tau}(x)$, where $x = (y_{i}, y_{j})$. On $N = 2R$ $\mathbb{F}_{q}$-independent points $x$, choose a nonzero vector $v \in \mathbb{F}_{q^{m}}^{N}$ orthogonal to $\tau^{1 - r}(x), \ldots, \tau^{w - 1}(x)$. By MRD duality, $\operatorname{wt}_{R}(v) = N$. For $0 \leqslant s < r$ and $0 \leqslant u < w$, we have $1 - r \leqslant u - s \leqslant w - 1$, so
\[
 \langle\tau^{s}(v), \tau^{u}(x)\rangle = \tau^{s}\bigl(\langle v, \tau^{u - s}(x)\rangle\bigr) = 0.
\]
Hence $M_{r}^{\tau}(v)$ generates $\ker M_{w}^{\tau}(x)$.

For any vector $z \in \mathbb{F}_{q^{m}}^{R}$ of rank $R$ and $\mathcal{D}_{s}(z) = \operatorname{row}_{\mathbb{F}_{q^{m}}}(M_{s}^{\tau}(z))$ with $1 < s < R$, the $s + 1 \leqslant R$ vectors $\tau^{-1}(z), \ldots, \tau^{s - 1}(z)$ are $\mathbb{F}_{q^{m}}$-linearly independent, so
\[
 \mathcal{D}_{s}(z) \cap \tau^{-1}\mathcal{D}_{s}(z) = \mathcal{D}_{s - 1}(z).
\]
Iterating this intersection recovers the one-dimensional subspace $\mathbb{F}_{q^{m}} z$ uniquely from $\mathcal{C}_{i}$ \cite{hm} (when $r = 1$, $\mathcal{C}_{i}$ is already that line). Because $\tau^{b}$ fixes $\mathcal{C}_{i}$ and commutes with $\tau^{-1}$, it fixes $\mathbb{F}_{q^{m}} z$. Normalizing a nonzero coordinate to $1$ therefore gives $z_{i} \in \mathbb{F}_{q^{b}}^{R}$ and $\lambda_{i} \in \mathbb{F}_{q^{m}}^{\times}$ with $v_{i} = \lambda_{i} z_{i}$.

Using the pair $(1, 2)$, apply a common invertible row operation to all $G_{i}$ so that $G_{1} = M_{r}^{\tau}(v_{1})$. For any $j > 1$, the pair $(1, j)$ satisfies $[G_{1} \mid - G_{j}] = U M_{r}^{\tau}(v_{1}', - v_{j}')$ for some $U \in \operatorname{GL}_{r}(\mathbb{F}_{q^{m}})$. By uniqueness of the generating vector up to a nonzero scalar, $v_{1}' = \gamma v_{1}$ for some $\gamma \in \mathbb{F}_{q^{m}}^{\times}$, which scales row $s$ of $M_{r}^{\tau}(v_{1})$ by $\tau^{s}(\gamma)$. Since $M_{r}^{\tau}(v_{1})$ has full row rank,
\[
 U = \operatorname{diag}\bigl(\gamma, \tau(\gamma), \ldots, \tau^{r - 1}(\gamma)\bigr)^{-1},
\]
and therefore $G_{j} = M_{r}^{\tau}(v_{j})$ with $v_{j} = \gamma^{-1}v_{j}'$. Applying the same identification to any pair $(i, j)$ shows that $(v_{i}, - v_{j})$ generates the initial Moore row for $(i, j)$ and hence has $\mathbb{F}_{q}$-rank $2R$.
\end{proof}

Pairing the two-group codeword $u_{i} = e_{s + 1}$, $u_{j} = - e_{s + 1}$ ($0 \leqslant s < r$) in \eqref{eq:zero-sum} with $\tau^{u}(y) \in \mathcal{C}^{\perp}$ ($0 \leqslant u < w$) and applying $\tau^{-u}$ shows that $\tau^{e}(v_{i})y_{i}^{\top}$ depends only on $e = s - u$. Writing $\mu_{e} \in \mathbb{F}_{q^{m}}$ for this common value and setting $t_{i} = \lambda_{i}^{-1}$ gives
\begin{equation}\label{eq:moments}
 \tau^{e}(z_{i})y_{i}^{\top} = \mu_{e}\tau^{e}(t_{i})
 \qquad (e \in I = [1 - w, r - 1]).
\end{equation}
Here $|I| = 2R - 1$, and at least one $\mu_{e}$ is nonzero because $I$ contains $R$ consecutive integers and $\operatorname{wt}_{R}(y_{i}) = R$.

\begin{proposition}\label{prop:trace-obstruction}
If $R < b < 2R$, every code of the form \eqref{eq:zero-sum} satisfying \eqref{eq:moore-cert} has $\ell \leqslant 2$.
\end{proposition}

\begin{proof}
Because $z_{i} \in \mathbb{F}_{q^{b}}^{R}$, the left-hand side of \eqref{eq:moments} is $b$-periodic in $e$. If $e, e + b \in I$ and $\mu_{e} \neq 0$, then $\mu_{e + b} \neq 0$ and
\[
 \frac{\tau^{e + b}(t_{i})}{\tau^{e}(t_{i})} = \frac{\mu_{e}}{\mu_{e + b}}
\]
is independent of $i$. Thus $\tau^{b}$ fixes $t_{i}/t_{j}$, so $t_{i}/t_{j} \in \mathbb{F}_{q^{b}}$. All $2R$ coordinates of $(v_{i}, v_{j})$ then lie in $\lambda_{i}\mathbb{F}_{q^{b}}$, contradicting $\operatorname{rank}_{\mathbb{F}_{q}}(v_{i}, v_{j}) = 2R > b$. Hence $\mu_{e} = 0$ for every residue class modulo $b$ occurring more than once in $I$.

Set $D = b - R > 0$. The indices in $I$ that occur once modulo $b$ form
\[
 J = [r - b, b - w], \qquad |J| = 2D + 1.
\]
Define $f(X) = \sum_{e \in J}\mu_{e}\tau^{e}(X)$. Shifting the lowest exponent to $0$ turns $f$ into a nonzero $\tau$-linearized polynomial of $\tau$-degree at most $2D$, so $\dim_{\mathbb{F}_{q}}(\ker f) \leqslant 2D$. Since $|I| = 2R - 1 \geqslant b$, every residue class modulo $b$ appears in $I$. For any $\xi \in \mathbb{F}_{q^{b}}$, multiply \eqref{eq:moments} by $\tau^{e}(\xi)$ and sum over one representative per residue class modulo $b$:
\begin{equation}\label{eq:trace-map}
 f(t_{i}\xi) = \sum_{v = 1}^{R} \operatorname{Tr}_{\mathbb{F}_{q^{b}}/\mathbb{F}_{q}}(\xi z_{i, v}) y_{i, v}.
\end{equation}
By nondegeneracy of $\operatorname{Tr}_{\mathbb{F}_{q^{b}}/\mathbb{F}_{q}}$ and $\mathbb{F}_{q}$-independence of $z_{i, 1}, \ldots, z_{i, R}$, \eqref{eq:trace-map} gives
\begin{equation}\label{eq:image-ker}
 f(t_{i}\mathbb{F}_{q^{b}}) = Y_{i} := \operatorname{span}_{\mathbb{F}_{q}}\{y_{i, 1}, \ldots, y_{i, R}\}, \qquad
 \dim_{\mathbb{F}_{q}}\bigl(t_{i}\mathbb{F}_{q^{b}} \cap \ker f\bigr) = b - R = D.
\end{equation}
Suppose $\sum_{i = 1}^{\ell} t_{i}e_{i} = 0$ with $e_{i} \in \mathbb{F}_{q^{b}}$. Then $\sum_{i = 1}^{\ell} f(t_{i}e_{i}\xi) = 0$ for all $\xi \in \mathbb{F}_{q^{b}}$. Because $Y_{1}, \ldots, Y_{\ell}$ form a direct sum over $\mathbb{F}_{q}$, we obtain $f(t_{i}e_{i}\xi) = 0$ for all $i$ and $\xi$. Since $f(t_{i}\mathbb{F}_{q^{b}}) = Y_{i} \neq 0$, every $e_{i} = 0$. Thus $t_{1}, \ldots, t_{\ell}$ are $\mathbb{F}_{q^{b}}$-linearly independent, and \eqref{eq:image-ker} implies
\[
 \ell D = \dim_{\mathbb{F}_{q}}\bigoplus_{i = 1}^{\ell}\bigl(t_{i}\mathbb{F}_{q^{b}} \cap \ker f\bigr) \leqslant \dim_{\mathbb{F}_{q}}(\ker f) \leqslant 2D,
\]
whence $\ell \leqslant 2$.
\end{proof}

\Needspace{10\baselineskip}
\begin{theorem}\label{thm:moore-small-b}
Suppose $R < b < 2R$ and $c = jr$ ($1 \leqslant j < \ell$). For every $m \geqslant n$ divisible by $b$ and every generator $\tau$ of $\operatorname{Gal}(\mathbb{F}_{q^{m}}/\mathbb{F}_{q})$, there exist local MRD codes defined over $\mathbb{F}_{q^{b}}$ and a code $\mathcal{C}$ satisfying \eqref{eq:moore-cert} if and only if $\ell = j + 1$ (equivalently, $k = r$).
\end{theorem}

\begin{proof}
Lemma~\ref{lem:puncture-reduce} and Proposition~\ref{prop:trace-obstruction} yield $\ell - j + 1 \leqslant 2$, while $k = (\ell - j)r > 0$ gives $\ell \geqslant j + 1$.

Conversely, let $\ell = j + 1$ and $n = \ell R \leqslant m$. If the $\mathbb{F}_{q}$-span $S \subseteq \mathbb{F}_{q^{m}}$ of previously chosen points has $\dim_{\mathbb{F}_{q}}(S) \leqslant m - R$, then not every $\mathbb{F}_{q^{b}}$-line in $\mathbb{F}_{q^{m}}^{\times}$ can intersect $S$ in dimension at least $b - R + 1$, since
\[
 \frac{q^{m} - 1}{q^{b} - 1}(q^{b - R + 1} - 1) > q^{m - R} - 1.
\]
Thus $\ell$ scaled copies of $\mathbb{F}_{q^{b}}$ supply $n$ jointly $\mathbb{F}_{q}$-independent points $v$. The generalized Gabidulin code generated by $M_{r}^{\tau}(v)$ has dimension $r$, minimum rank distance $n - r + 1 = w + 1$, local codes defined over $\mathbb{F}_{q^{b}}$, and dual $\operatorname{row}_{\mathbb{F}_{q^{m}}}(M_{w}^{\tau}(y))$ on $\mathbb{F}_{q}$-independent points $y$ by the duality argument in Lemma~\ref{lem:two-group-moore}.
\end{proof}

At $q = 2$, $b = 8$, $R = 7$, $r = 6$, and $\ell = 9$, Theorem~\ref{thm:moore-small-b} shows that no optimal $[63, 48, 9]$ code with local parity checks over $\mathbb{F}_{256}$ can be contained in a generalized Gabidulin code of length $63$ and distance $9$ for any extension degree $m$ divisible by $8$. For $b \geqslant 2R$, define the \emph{type} of repair group $i$ in Lemma~\ref{lem:two-group-moore} as the $\mathbb{F}_{q^{b}}^{\times}$-orbit of $\operatorname{span}_{\mathbb{F}_{q}}\{z_{i, 1}, \ldots, z_{i, R}\} \subseteq \mathbb{F}_{q^{b}}$, and let $N_{q}(b, R)$ denote the number of $\mathbb{F}_{q^{b}}^{\times}$-orbits of $R$-dimensional $\mathbb{F}_{q}$-subspaces of $\mathbb{F}_{q^{b}}$.

\begin{lemma}\label{lem:type-cap}
In the reduced setting $c = r$ of \eqref{eq:zero-sum}--\eqref{eq:moments}, every type other than a scalar multiple of $\mathbb{F}_{q^{R}}$ occurs at most $2R - 2$ times.
\end{lemma}

\begin{proof}
Restrict to the repair groups of one type. Absorbing scalars into $\lambda_{i}$ and applying $\mathbb{F}_{q}$-linear coordinate changes within each block (transforming $y_{i}$ by the inverse transpose), we may assume every $z_{i}$ equals a single vector $z \in \mathbb{F}_{q^{b}}^{R}$. Let $Z \in \mathbb{F}_{q^{m}}^{(2R - 1)\times R}$ be the matrix with rows $\tau^{e}(z)$ for $e \in I$.

We claim that every row of $Z$ lies in the $\mathbb{F}_{q^{m}}$-span of the remaining rows. Deleting any noncentral row leaves $R$ consecutive $\tau$-powers, which have rank $R$. Deleting the central row $e_{c} = r - R$ leaves two blocks of $R - 1$ consecutive $\tau$-powers separated by $\tau^{R}$. If those $2R - 2$ rows had rank strictly less than $R$, the two blocks would share the same $\mathbb{F}_{q^{m}}$-span; by the intersection argument in Lemma~\ref{lem:two-group-moore}, the line $\mathbb{F}_{q^{m}} z$ would be fixed by $\tau^{R}$. The ratios of its entries would then lie in $\mathbb{F}_{q^{b}} \cap \mathbb{F}_{q^{\gcd(R, m)}} = \mathbb{F}_{q^{\gcd(R, b)}}$, forcing $R \mid b$ and placing $z$ in the excluded subfield type.

Choose $e_{0} \in I$ with $\mu_{e_{0}} \neq 0$. By the claim above, there exist $h_{e} \in \mathbb{F}_{q^{m}}$ with $h_{e_{0}} \neq 0$ such that $\sum_{e \in I} h_{e}\tau^{e}(z) = 0$. Combining this relation with \eqref{eq:moments} shows that every $t_{i}$ of this type lies in the kernel of the nonzero $\tau$-linearized polynomial
\[
 \sum_{e \in I} h_{e}\mu_{e}\tau^{e},
\]
which has $\tau$-degree at most $2R - 2$ after shifting the lowest exponent to $0$. If $\sum_{i} d_{i}t_{i} = 0$ with $d_{i} \in \mathbb{F}_{q}$, then \eqref{eq:moments} yields $Z(\sum_{i} d_{i}y_{i})^{\top} = 0$, contradicting $\operatorname{rank}_{\mathbb{F}_{q^{m}}}(Z) = R$ and the $\mathbb{F}_{q}$-independence of the $y_{i}$. Thus the $t_{i}$ are $\mathbb{F}_{q}$-independent, and the kernel dimension bound leaves at most $2R - 2$ groups.
\end{proof}

\Needspace{8\baselineskip}
\begin{theorem}\label{thm:moore-divisibility}
Fix $q, R, r, b, j$. As $m$ varies over multiples of $b$, arbitrarily many repair groups satisfying \eqref{eq:moore-cert} with $c = jr$ exist if and only if $R \mid b$. When $R \nmid b$, every such code satisfies
\[
 \ell \leqslant j - 1 + (2R - 2)N_{q}(b, R).
\]
When $R \mid b$, optimal codes satisfying \eqref{eq:moore-cert} exist for every $m \geqslant \ell R$ divisible by $b$.
\end{theorem}

\begin{proof}
When $R \nmid b$, no $R$-dimensional $\mathbb{F}_{q}$-subspace of $\mathbb{F}_{q^{b}}$ is a scalar multiple of $\mathbb{F}_{q^{R}}$, so Lemmas~\ref{lem:puncture-reduce} and~\ref{lem:type-cap} give $\ell - (j - 1) \leqslant (2R - 2)N_{q}(b, R)$. When $R \mid b$, apply Theorem~\ref{thm:subfield-checks} over $\mathbb{F}_{q^{R}} \subseteq \mathbb{F}_{q^{b}}$.
\end{proof}

Using a $q^{b}$-Moore matrix over $\mathbb{F}_{q^{m}}/\mathbb{F}_{q^{b}}$ shows that optimal codes do exist in the parameter range excluded by Theorem~\ref{thm:moore-small-b}.

\Needspace{8\baselineskip}
\begin{corollary}\label{cor:non-gabidulin}
Assume $R < b < 2R$, $k = (\ell - j)r > r$, and $h = m/b \geqslant \ell r$. Let $G_{0} = \operatorname{diag}(G_{1}, \ldots, G_{\ell})$, where each $G_{i} \in \mathbb{F}_{q^{b}}^{r\times R}$ generates an $[R, r, \delta]$ MRD code, and let $W \in \mathbb{F}_{q^{m}}^{k\times \ell r}$ be the $q^{b}$-Moore matrix of $k$ consecutive $\sigma^{b}$-powers on $\ell r$ elements of $\mathbb{F}_{q^{m}}$ linearly independent over $\mathbb{F}_{q^{b}}$. Then $G = W G_{0}$ generates an optimal $[n, k, d^{*}]$ code over $\mathbb{F}_{q^{m}}$ with $(r, \delta)$-rank locality that is not contained in any generalized Gabidulin code over $\mathbb{F}_{q^{m}}/\mathbb{F}_{q}$ of length $n$ and minimum rank distance $d^{*}$.
\end{corollary}

\begin{proof}
Write $t = \ell - j - 1$, so that $k = (t + 1)r$. Take any matrix $A \in \mathbb{F}_{q}^{n\times(tR + r)}$ of full column rank $tR + r$. By column operations over $\mathbb{F}_{q}$, bring $A$ into block column-echelon form so that $v_{i}$ columns have their first nonzero block in group $i$, forming an $R \times v_{i}$ diagonal block $A_{i}$ of rank $v_{i}$. Because $G_{i}$ generates an $[R, r, \delta]$ MRD code over $\mathbb{F}_{q^{b}}$, each product $G_{i}A_{i}$ has $\mathbb{F}_{q^{b}}$-rank $\min(v_{i}, r)$. Since $0 \leqslant v_{i} \leqslant R$ and $\sum_{i = 1}^{\ell} v_{i} = tR + r$, the sum of $\min(v_{i}, r)$ is minimized when $t$ groups take the value $R$ and one group takes $r$, so that
\[
 \operatorname{rank}_{\mathbb{F}_{q^{b}}}(G_{0}A) \geqslant \sum_{i = 1}^{\ell} \min(v_{i}, r) \geqslant tr + r = k.
\]
Selecting $k$ $\mathbb{F}_{q^{b}}$-independent columns of $G_{0}A$ and multiplying on the left by $W$ produces a nonsingular $q^{b}$-Moore matrix over $\mathbb{F}_{q^{m}}/\mathbb{F}_{q^{b}}$. Thus $\operatorname{rank}_{\mathbb{F}_{q^{m}}}(GA) = k$ for every such $A$, which proves $d_{R}(\mathcal{C}) = d^{*} = n - (tR + r) + 1$. If $\mathcal{C}$ were contained in a generalized Gabidulin code of length $n$ and minimum rank distance $d^{*}$, duality would give \eqref{eq:moore-cert}, contradicting Theorem~\ref{thm:moore-small-b}.
\end{proof}

\subsection{Exact extension degree for a single global parity check}\label{subsec:single-check}

When $c = 1$ and $r \geqslant 2$, the Singleton-like bound \eqref{eq:bound} gives $d^{*} = \delta + 1$, so a subcode of the direct product of local codes is optimal if and only if it contains no nonzero word of rank weight $\delta$. In any such word, every nonzero local block already has rank $\delta$, and its coordinates span the same $\delta$-dimensional $\mathbb{F}_{q}$-subspace as the entire word. Given a local MRD code $\mathcal{L} \subseteq \mathbb{F}_{q^{b}}^{R}$ and a $\delta$-dimensional $\mathbb{F}_{q}$-subspace $T \in \operatorname{Gr}_{\mathbb{F}_{q}}(\delta, \mathbb{F}_{q^{b}})$, we set
\[
 V(T) = \mathcal{L} \cap T^{R}, \qquad p(T) = \dim_{\mathbb{F}_{q}} V(T), \qquad
 p_{\max} = \max_{T \in \operatorname{Gr}_{\mathbb{F}_{q}}(\delta, \mathbb{F}_{q^{b}})} p(T).
\]

\Needspace{10\baselineskip}
\begin{theorem}\label{thm:single-check}
Let $r \geqslant 2$ and $c = 1$, with every repair group using the same $[R, r, \delta]$ local MRD code $\mathcal{L} \subseteq \mathbb{F}_{q^{b}}^{R}$. Suppose $f : \mathbb{F}_{q^{b}}^{R} \to \mathbb{F}_{q^{b}}$ is an $\mathbb{F}_{q^{b}}$-linear functional such that $\mathcal{L} \cap \ker f$ has minimum rank distance at least $\delta + 1$. Write $\ell = \ell_{0}b + u$ with $0 \leqslant u < b$. The least multiple $m_{\min}$ of $b$ permitting an optimal $[\ell R, \ell r - 1, \delta + 1]$ code over $\mathbb{F}_{q^{m}}$ with these local parity checks satisfies
\begin{equation}\label{eq:one-check-bounds}
 b\left\lceil\frac{\ell p_{\max}}{b}\right\rceil \leqslant m_{\min} \leqslant b\bigl(\ell_{0} p_{\max} + \min(p_{\max}, u)\bigr).
\end{equation}
Every multiple of $b$ at or above the upper bound admits an explicit global parity-check row, with equality whenever $u \in \{0, 1\}$ and for all $\ell$ when $p_{\max} = 1$.
\end{theorem}

\begin{proof}
Every word in $V(T)^{\ell}$ has rank weight at most $\delta$. Any valid global parity-check functional must therefore be $\mathbb{F}_{q}$-injective on $V(T)^{\ell}$, forcing $m \geqslant \ell p(T)$ and hence the lower bound in \eqref{eq:one-check-bounds}.

Conversely, suppose a global parity-check functional is injective on $V(T)^{\ell}$ for every $T \in \operatorname{Gr}_{\mathbb{F}_{q}}(\delta, \mathbb{F}_{q^{b}})$. Let $x \in (\mathcal{L} \otimes_{\mathbb{F}_{q^{b}}} \mathbb{F}_{q^{m}})^{\ell}$ have rank weight $\delta$, and pick a nonzero block $x_{i}$ with rank support $W_{0} \subseteq \mathbb{F}_{q}^{R}$ ($\dim_{\mathbb{F}_{q}} W_{0} = \delta$). On $\mathcal{L}$, the $r - 1$ independent $\mathbb{F}_{q}$-linear equations defining $W_{0}$ leave a one-dimensional subspace over $\mathbb{F}_{q^{b}}$, so
\begin{gather*}
 \dim_{\mathbb{F}_{q^{b}}}\bigl(\mathcal{L} \cap (W_{0} \otimes_{\mathbb{F}_{q}} \mathbb{F}_{q^{b}})\bigr) = 1, \\
 (\mathcal{L} \otimes_{\mathbb{F}_{q^{b}}} \mathbb{F}_{q^{m}}) \cap (W_{0} \otimes_{\mathbb{F}_{q}} \mathbb{F}_{q^{m}})
 = \bigl(\mathcal{L} \cap (W_{0} \otimes_{\mathbb{F}_{q}} \mathbb{F}_{q^{b}})\bigr) \otimes_{\mathbb{F}_{q^{b}}} \mathbb{F}_{q^{m}}.
\end{gather*}
Hence $x_{i} = \lambda v$ for some $\lambda \in \mathbb{F}_{q^{m}}^{\times}$ and $v \in \mathcal{L}$. The coordinates of $v$ span a $\delta$-dimensional $\mathbb{F}_{q}$-subspace $T \subseteq \mathbb{F}_{q^{b}}$. Since $\operatorname{wt}_{R}(\lambda^{-1}x) = \delta$, all entries of $\lambda^{-1}x$ lie in $T$, so $\lambda^{-1}x \in V(T)^{\ell}$.

Since $d_{R}(\mathcal{L} \cap \ker f) \geqslant \delta + 1$, the map $f$ is injective on $V(T)$ and $\dim_{\mathbb{F}_{q}} f(V(T)) \leqslant p_{\max}$. Partition the $\ell$ repair groups into $\ell_{0}$ subsets of size $b$ and, if $u > 0$, one subset of size $u$. Within each subset $I$ of size $v$, choose $\mathbb{F}_{q}$-independent elements $\omega_{i} \in \mathbb{F}_{q^{b}}$ ($i \in I$) and put $d_{v} = \min(v, p_{\max})$. Assign distinct elements $\kappa_{I, t}$ from an $\mathbb{F}_{q^{b}}$-basis of $\mathbb{F}_{q^{m}}$ to the pairs $(I, t)$ with $0 \leqslant t < d_{v}$; this uses $\ell_{0} p_{\max} + \min(p_{\max}, u)$ basis vectors. Impose the single global parity check
\begin{equation}\label{eq:one-check-row}
 \sum_{i = 1}^{\ell} \beta_{i} f(x_{i}) = 0, \qquad
 \beta_{i} = \sum_{t = 0}^{d_{v} - 1} \kappa_{I, t}\omega_{i}^{[t]} \quad (i \in I).
\end{equation}
For $x \in V(T)^{\ell}$, we have $f(x_{i}) \in \mathbb{F}_{q^{b}}$ for all $i$. Reading off the $\kappa_{I, t}$-coefficients in \eqref{eq:one-check-row} gives
\[
 \sum_{i \in I} \omega_{i}^{[t]} f(x_{i}) = 0 \qquad (0 \leqslant t < d_{v}).
\]
Since the vector $(f(x_{i}))_{i \in I}$ has $\mathbb{F}_{q}$-rank at most $d_{v}$, the Moore determinant criterion forces $f(x_{i}) = 0$, and hence $x_{i} = 0$, for all $i$. The global equation is nonzero on the direct product of local codes, so its kernel has dimension $\ell r - 1$.
\end{proof}

For local Moore parity checks $M_{a}(z)$ on an $\mathbb{F}_{q}$-basis $z = (z_{1}, \ldots, z_{R})$ of $Z \subseteq \mathbb{F}_{q^{b}}$, take $f(x) = z^{[a]}x^{\top}$. For $\mathbb{F}_{q}$-subspaces $A, A' \subseteq \mathbb{F}_{q^{b}}$, write $AA' = \operatorname{span}_{\mathbb{F}_{q}}\{xy : x \in A, \ y \in A'\}$ and $A^{\perp_{\mathrm{Tr}}} = \{y \in \mathbb{F}_{q^{b}} : \operatorname{Tr}_{\mathbb{F}_{q^{b}}/\mathbb{F}_{q}}(yA) = 0\}$.

\begin{proposition}\label{prop:moore-subspace-dim}
For local parity checks $M_{a}(z)$ on a basis $z$ of $Z \subseteq \mathbb{F}_{q^{b}}$,
\[
 p_{\max} = b - \min_{U \in \operatorname{Gr}_{\mathbb{F}_{q}}(\delta, \mathbb{F}_{q^{b}})} \dim_{\mathbb{F}_{q}}(Z^{\perp_{\mathrm{Tr}}} U).
\]
If $R < b$ and $Z = \operatorname{span}_{\mathbb{F}_{q}}\{1, \alpha, \ldots, \alpha^{R - 1}\}$ with $\mathbb{F}_{q}(\alpha) = \mathbb{F}_{q^{b}}$, then $p_{\max} = r$. When $R = b - 1$, every $T \in \operatorname{Gr}_{\mathbb{F}_{q}}(\delta, \mathbb{F}_{q^{b}})$ satisfies $p(T) = r$.
\end{proposition}

\begin{proof}
Let $t_{1}, \ldots, t_{\delta}$ be an $\mathbb{F}_{q}$-basis of $T$. Every $x \in T^{R}$ can be written uniquely as $x_{v} = \sum_{j = 1}^{\delta} t_{j} B_{j, v}$ with $B_{j, v} \in \mathbb{F}_{q}$. Setting $u_{j} = \sum_{v = 1}^{R} B_{j, v} z_{v} \in Z$ identifies $T^{R}$ with $Z^{\delta}$. Applying $\sigma^{-e}$ to the local parity-check equations $\sum_{v = 1}^{R} z_{v}^{[e]} x_{v} = 0$ transforms them into
\[
 \sum_{j = 1}^{\delta} t_{j}^{[-e]} u_{j} = 0 \qquad (0 \leqslant e < a).
\]
The resulting $a \times \delta$ Moore matrix with shifts $0, -1, \ldots, -(a - 1)$ has a one-dimensional kernel over $\mathbb{F}_{q^{b}}$, spanned by a vector $u^{0} \in \mathbb{F}_{q^{b}}^{\delta}$ of rank $\delta$. Let $U = \operatorname{span}_{\mathbb{F}_{q}}\{u_{1}^{0}, \ldots, u_{\delta}^{0}\}$. A scalar multiple $\lambda u^{0}$ ($\lambda \in \mathbb{F}_{q^{b}}$) lies in $Z^{\delta}$ if and only if $\lambda U \subseteq Z$, or equivalently $\operatorname{Tr}_{\mathbb{F}_{q^{b}}/\mathbb{F}_{q}}(\lambda UZ^{\perp_{\mathrm{Tr}}}) = 0$. Therefore
\[
 p(T) = \dim_{\mathbb{F}_{q}}\{\lambda \in \mathbb{F}_{q^{b}} : \lambda U \subseteq Z\} = b - \dim_{\mathbb{F}_{q}}(Z^{\perp_{\mathrm{Tr}}} U).
\]
Conversely, every $U \in \operatorname{Gr}_{\mathbb{F}_{q}}(\delta, \mathbb{F}_{q^{b}})$ with basis $u_{1}^{0}, \ldots, u_{\delta}^{0}$ determines a rank-$\delta$ solution $t$ to $\sum_{j = 1}^{\delta} (u_{j}^{0})^{[e]} t_{j} = 0$ ($0 \leqslant e < a$), establishing the formula for $p_{\max}$.

Now let $P_{v} = \operatorname{span}_{\mathbb{F}_{q}}\{1, \alpha, \ldots, \alpha^{v - 1}\}$ and take $Z = P_{R}$ with $R < b$. Pick a nonzero $\xi \in P_{b - 1}^{\perp_{\mathrm{Tr}}}$; by dimension count we have $P_{R}^{\perp_{\mathrm{Tr}}} = \xi P_{b - R}$. Because $\mathbb{F}_{q}[\alpha] = \mathbb{F}_{q^{b}}$, no proper nonzero $\mathbb{F}_{q}$-subspace of $\mathbb{F}_{q^{b}}$ is stable under multiplication by $\alpha$. Each inclusion in the chain
\[
 U \subseteq U + \alpha U \subseteq \cdots \subseteq P_{b - R}U
\]
must therefore increase the $\mathbb{F}_{q}$-dimension by at least $1$ until $\mathbb{F}_{q^{b}}$ is reached. It follows that $\dim_{\mathbb{F}_{q}}(P_{b - R}U) \geqslant \min(b, \delta + b - R - 1) = b - r$, with equality at $U = P_{\delta}$, so $p_{\max} = r$. When $R = b - 1$, we have $\dim_{\mathbb{F}_{q}} Z^{\perp_{\mathrm{Tr}}} = 1$, whence $\dim_{\mathbb{F}_{q}}(Z^{\perp_{\mathrm{Tr}}} U) = \delta$ and $p(T) = b - \delta = r$ for all $T$.
\end{proof}

\Needspace{8\baselineskip}
\begin{corollary}\label{cor:exact-one-check}
Let $R = b - 1$, $2 \leqslant r < R$, and $\ell = \ell_{0}b + u$ with $u \in \{0, 1\}$. Among all choices of $[R, r, \delta]$ local MRD codes defined over $\mathbb{F}_{q^{b}}$ (not necessarily equal) and all global parity-check equations, the least extension degree divisible by $b$ admitting an optimal $[\ell R, \ell r - 1, \delta + 1]$ code over $\mathbb{F}_{q^{m}}$ is
\[
 m_{\min} = b(\ell_{0}r + u).
\]
\end{corollary}

\begin{proof}
For any local MRD code $\mathcal{L}_{i} \subseteq \mathbb{F}_{q^{b}}^{R}$ and $T \in \operatorname{Gr}_{\mathbb{F}_{q}}(\delta, \mathbb{F}_{q^{b}})$, restricting $\mathbb{F}_{q^{b}}^{R}$ to $T^{R}$ imposes at most $R(b - \delta)$ linear conditions over $\mathbb{F}_{q}$, giving $p_{i}(T) \geqslant br - R(b - \delta) = r$. Injectivity on $\prod_{i = 1}^{\ell} V_{i}(T)$ forces $m \geqslant \ell r$, hence $m \geqslant b\lceil\ell r/b\rceil = b(\ell_{0}r + u)$. Theorem~\ref{thm:single-check} and Proposition~\ref{prop:moore-subspace-dim} attain this bound.
\end{proof}

For $q = 2$, $b = 8$, $R = 7$, $r = 6$, and $\ell = 8L + 1$, Corollary~\ref{cor:exact-one-check} gives optimal codes $[7(8L + 1), 6(8L + 1) - 1, 3]$ with local parity checks over $\mathbb{F}_{256}$ at $m_{\min} = 48L + 8$:
\[
 \begin{array}{c|ccc}
 \ell & 9 & 17 & 25 \\ \hline
 [n, k, d] & [63, 53, 3] & [119, 101, 3] & [175, 149, 3] \\
 m_{\min} & 56 & 104 & 152
 \end{array}
\]

At $r = b - 2$ (a single local parity check per group), maximum scattered subspaces attain the upper bound $\ell_{\max}(b, m) \leqslant \lfloor m/(b - 2)\rfloor$ without residue restrictions on $\ell$.

\Needspace{10\baselineskip}
\begin{theorem}\label{thm:hyperplane-exact}
Suppose $c = 1$, $R = b - 1$, $r = b - 2$, and $h = m/b \geqslant b - 2$. If $b \geqslant 4$ is even, or if $b \geqslant 5$ is odd and $\lfloor 2h/(b - 2)\rfloor$ is even, then for every prime power $q$,
\[
 \ell_{\max}(b, m) = \left\lfloor\frac{m}{b - 2}\right\rfloor,
\]
attained using the same single local MRD parity check over $\mathbb{F}_{q^{b}}$ in every repair group.
\end{theorem}

\begin{proof}
As in Corollary~\ref{cor:exact-one-check}, every $2$-dimensional $\mathbb{F}_{q}$-subspace $T \subseteq \mathbb{F}_{q^{b}}$ satisfies $p_{i}(T) \geqslant 2R - b = b - 2$, so $\ell_{\max}(b, m) \leqslant \lfloor m/(b - 2)\rfloor$ for arbitrary local codes defined over $\mathbb{F}_{q^{b}}$.

For the reverse inequality, fix a local MRD parity-check vector $z \in \mathbb{F}_{q^{b}}^{R}$ (whose entries span a hyperplane of $\mathbb{F}_{q^{b}}$ over $\mathbb{F}_{q}$) and set $f(x) = z^{[1]}x^{\top}$. By Proposition~\ref{prop:moore-subspace-dim}, $\dim_{\mathbb{F}_{q}} V(T) = b - 2$ for every $2$-dimensional $\mathbb{F}_{q}$-subspace $T \subseteq \mathbb{F}_{q^{b}}$. Since $z$ and $z^{[1]}$ define a code of minimum rank distance $3$, $f$ is injective on $V(T)$. Hence $(f(x_{1}), \ldots, f(x_{\ell})) \in \mathbb{F}_{q^{b}}^{\ell}$ has rank weight at most $b - 2$ over $\mathbb{F}_{q}$ for every $x \in V(T)^{\ell}$.

Set
\begin{equation}\label{eq:scat-lk}
 \ell = \left\lfloor\frac{bh}{b - 2}\right\rfloor, \qquad
 k_{0} = \ell - h = \left\lfloor\frac{2h}{b - 2}\right\rfloor \geqslant 2.
\end{equation}
Let $\mathcal{C}_{0} \subseteq \mathbb{F}_{q^{b}}^{\ell}$ be an $\mathbb{F}_{q^{b}}$-linear $[\ell, k_{0}]$ code of minimum rank distance at least $b - 1$ over $\mathbb{F}_{q}$, with parity-check matrix $H \in \mathbb{F}_{q^{b}}^{h\times\ell}$. In an $\mathbb{F}_{q^{b}}$-basis $(\gamma_{1}, \ldots, \gamma_{h})$ of $\mathbb{F}_{q^{m}}$, define
\[
 \beta_{i} = \sum_{j = 1}^{h} \gamma_{j} H_{j, i} \qquad (1 \leqslant i \leqslant \ell).
\]
For $s_{1}, \ldots, s_{\ell} \in \mathbb{F}_{q^{b}}$, the equation $\sum_{i = 1}^{\ell} \beta_{i} s_{i} = 0$ is equivalent to $H(s_{1}, \ldots, s_{\ell})^{\top} = 0$. Taking $s_{i} = f(x_{i})$ for $x \in V(T)^{\ell}$, the rank bound $b - 2 < b - 1$ forces $s_{i} = 0$ and hence $x_{i} = 0$ for all $i$.

By hypothesis, $bk_{0}$ is even, so there exists a maximum scattered $\mathbb{F}_{q}$-subspace $W \subset \mathbb{F}_{q^{b}}^{k_{0}}$ with $\dim_{\mathbb{F}_{q}} W = bk_{0}/2$ and $\dim_{\mathbb{F}_{q}}(W \cap \mathbb{F}_{q^{b}} v) \leqslant 1$ for every nonzero $v \in \mathbb{F}_{q^{b}}^{k_{0}}$ \cite{cmz}. Let $G_{0} \in \mathbb{F}_{q^{b}}^{k_{0}\times(bk_{0}/2)}$ have columns forming an $\mathbb{F}_{q}$-basis of $W^{\perp_{\mathrm{Tr}}}$ under $(u, w) \mapsto \operatorname{Tr}_{\mathbb{F}_{q^{b}}/\mathbb{F}_{q}}(u \cdot w)$. For $0 \neq v \in \mathbb{F}_{q^{b}}^{k_{0}}$, let $A_{v} \subseteq \mathbb{F}_{q^{b}}$ be the $\mathbb{F}_{q}$-span of the entries of $v^{\top}G_{0}$. Then
\[
 A_{v}^{\perp_{\mathrm{Tr}}}
 = \{\lambda \in \mathbb{F}_{q^{b}} : \operatorname{Tr}_{\mathbb{F}_{q^{b}}/\mathbb{F}_{q}}(\lambda v^{\top}u) = 0 \text{ for all } u \in W^{\perp_{\mathrm{Tr}}}\}
 = \{\lambda \in \mathbb{F}_{q^{b}} : \lambda v \in W\}.
\]
Multiplication by $v$ identifies $A_{v}^{\perp_{\mathrm{Tr}}}$ with $W \cap \mathbb{F}_{q^{b}} v$, so $\dim_{\mathbb{F}_{q}} A_{v}^{\perp_{\mathrm{Tr}}} \leqslant 1$ and $\dim_{\mathbb{F}_{q}} A_{v} \geqslant b - 1$. Thus $\operatorname{rank}_{\mathbb{F}_{q^{b}}}(G_{0}) = k_{0}$ and every nonzero codeword $v^{\top}G_{0}$ has rank weight at least $b - 1$. From \eqref{eq:scat-lk} we have $(b - 2)k_{0} \leqslant 2h$, so $bk_{0}/2 \leqslant h + k_{0} = \ell$. Padding $G_{0}$ with $\ell - bk_{0}/2$ zero columns yields $\mathcal{C}_{0}$.
\end{proof}

At $q = 2$, $b = 8$, $R = 7$, and $r = 6$, the local parity-check vector $z = (1, \alpha, \ldots, \alpha^{6})$ over $\mathbb{F}_{256}$ achieves $\ell_{\max}(8, 8h) = \lfloor 8h/6\rfloor$ for $h \geqslant 6$, yielding optimal codes $[70, 59, 3]$ over $\mathbb{F}_{2^{64}}$ and $[147, 125, 3]$ over $\mathbb{F}_{2^{128}}$.

\begin{remark}[Sidon spaces as local evaluation sets]\label{rem:sidon}
Suppose $Z \subseteq \mathbb{F}_{q^{b}}$ is a Sidon space, that is, $\dim_{\mathbb{F}_{q}}(Z \cap \lambda Z) \leqslant 1$ for all $\lambda \in \mathbb{F}_{q^{b}} \setminus \mathbb{F}_{q}$ \cite{rrt}. If $sU, tU \subseteq Z$ for $\mathbb{F}_{q}$-independent $s, t \in \mathbb{F}_{q^{b}}$, then $sU \subseteq Z \cap (s/t)Z$, contradicting $\dim_{\mathbb{F}_{q}} U = \delta \geqslant 2$. Hence $p_{\max} = 1$, and Theorem~\ref{thm:single-check} gives $m_{\min} = b\lceil\ell/b\rceil$ for all $\ell$. Over $\mathbb{F}_{256} = \mathbb{F}_{2}(\alpha)$, the pairwise products of $1, \alpha, \alpha^{3}$ have distinct degrees $0, 1, 2, 3, 4, 6 < 8$, so $Z = \operatorname{span}_{\mathbb{F}_{2}}\{1, \alpha, \alpha^{3}\}$ is a Sidon space yielding an optimal $[24, 15, 3]$ code already over $\mathbb{F}_{256}$.
\end{remark}

\subsection{Explicit points in a tower basis}\label{subsec:tower}

For the parameters of Corollary~\ref{cor:sharp}, we have $R = b - 1$ and $h = RL + 1$. Take $\gamma \in \mathbb{F}_{q^{m}}$ of degree $h$ over $\mathbb{F}_{q^{b}}$, and work in the $\mathbb{F}_{q^{b}}$-basis $1, \gamma, \ldots, \gamma^{h - 1}$. We define $\ell = h + L$ group multipliers by
\begin{align}
 \beta_{i} & = \gamma^{i - 1} & & (1 \leqslant i \leqslant h), \notag \\
 \beta_{h + j} & = \sum_{v = 1}^{R} \alpha^{b - v}\gamma^{R(j - 1) + v - 1} & & (1 \leqslant j \leqslant L). \label{eq:starts}
\end{align}
Let $\pi : \mathbb{F}_{q^{b}} \to \mathbb{F}_{q}$ extract the coefficient of $\alpha^{b - 1}$ in the basis $1, \alpha, \ldots, \alpha^{b - 1}$, applied coordinatewise in the tower basis of $\mathbb{F}_{q^{m}}/\mathbb{F}_{q^{b}}$. Under $\pi$, the first $h$ groups map to $0$, while group $h + j$ maps into coordinates $R(j - 1), \ldots, Rj - 1$ via the $R \times R$ matrix
\begin{equation}\label{eq:tri-proj}
 \bigl(\pi(\alpha^{b - v + i})\bigr)_{1 \leqslant v \leqslant R, \ 0 \leqslant i < R}.
\end{equation}
The $(v, i)$-entry in \eqref{eq:tri-proj} is $0$ for $i < v - 1$ and $1$ for $i = v - 1$, so \eqref{eq:tri-proj} is unit upper triangular. Because these $L$ blocks occupy disjoint coordinates, any $\mathbb{F}_{q}$-linear relation among the $n$ points must vanish on the last $L$ groups, and the tower basis then forces it to vanish on the first $h$ groups.

For an exponent $e$ with $\rho = e \bmod b$, put $i = R(j - 1) + v$ and define
\begin{equation}\label{eq:horner-adj}
 \widetilde{P}_{i, \rho} = P_{i, \rho} + (\alpha^{b - v})^{[\rho]} P_{h + j, \rho}, \qquad
 \widetilde{P}_{h, \rho} = P_{h, \rho}.
\end{equation}
Substituting \eqref{eq:starts} and \eqref{eq:horner-adj} into the syndrome yields
\begin{equation}\label{eq:horner-eval}
 S_{e} = \sum_{i = 1}^{h} (\gamma^{[e]})^{i - 1}\widetilde{P}_{i, \rho}.
\end{equation}
We compute \eqref{eq:horner-adj} once per residue $\rho$ using multiplications in $\mathbb{F}_{q^{b}}$, and then evaluate \eqref{eq:horner-eval} in $h - 1$ Horner steps at $\gamma^{[e]}$. In Section~\ref{sec:bench} we take $\mathbb{F}_{256} = \mathbb{F}_{2}[X]/(X^{8} + X^{4} + X^{3} + X^{2} + 1)$, $\alpha = X \bmod (X^{8} + X^{4} + X^{3} + X^{2} + 1)$, and tower moduli
\[
 Y^{8} + Y^{3} + Y + 1 + \alpha^{3}, \qquad
 Y^{15} + Y + 1, \qquad
 Y^{22} + Y^{11} + Y + 1 + \alpha^{3}
\]
for $h = 8, 15, 22$. Because $\gcd(15, 8) = 1$, the trinomial $Y^{15} + Y + 1$ remains irreducible over $\mathbb{F}_{256}$, so at $h = 15$ multiplication by $\gamma^{[e]}$ uses only XOR operations.

\subsection{Unique decoding via the ambient Gabidulin code}\label{subsec:dual-decode}

Set $i = n - d^{*} + 1$. The code $\mathcal{C}$ of Theorem~\ref{thm:subfield-checks} is a subcode of $\mathcal{G}_{n - i}(y)^{\perp}$, and both codes have minimum rank distance $d^{*}$. Choose a nonzero vector $v \in \mathcal{G}_{n - 1}(y)^{\perp}$; by MRD duality, $\operatorname{wt}_{R}(v) = n$. For $0 \leqslant j < i$ and $0 \leqslant u < n - i$, we have $u + j \leqslant n - 2$ and
\[
 \langle v^{[-j]}, y^{[u]}\rangle^{[j]} = \langle v, y^{[u + j]}\rangle = 0,
\]
so $\mathcal{G}_{n - i}(y)^{\perp}$ is the Gabidulin code $\mathcal{G}_{i}(x)$ on the evaluation vector $x = v^{[-(i - 1)]}$.

Write a received vector as $z_{j} = f(x_{j}) + e_{j}$ ($1 \leqslant j \leqslant n$) with $\deg_{q} f \leqslant D = i - 1$ and $\operatorname{wt}_{R}(e) \leqslant \tau = \lfloor(d^{*} - 1)/2\rfloor$. Loidreau's decoder \cite{loidreau} finds a nonzero pair $(N, V)$ of linearized polynomials satisfying
\begin{equation}\label{eq:loidreau}
 N(x_{j}) = V(z_{j}) \quad (1 \leqslant j \leqslant n), \qquad
 \deg_{q} N \leqslant D + \tau, \qquad \deg_{q} V \leqslant \tau.
\end{equation}
If $V_{0}$ is the subspace polynomial vanishing on the error values, then $(V_{0} \circ f, V_{0})$ satisfies \eqref{eq:loidreau}. On the kernel of the $\mathbb{F}_{q}$-linear map $x_{j} \mapsto e_{j}$, which has $\mathbb{F}_{q}$-dimension at least $n - \tau$, every solution of \eqref{eq:loidreau} satisfies
\[
 (N - V \circ f)(x) = 0.
\]
Since $D + \tau < n - \tau$, the kernel dimension bound forces $N = V \circ f$ and hence $V \neq 0$. Solving \eqref{eq:loidreau} and left-dividing $N$ by $V$ takes $O(n^{3})$ operations in $\mathbb{F}_{q^{m}}$.

\section{Code length and the subfield of local parity checks}\label{sec:tradeoff}

We now allow distinct $[R, r, \delta]$ local MRD codes $\mathcal{L}_{i} \subseteq \mathbb{F}_{q^{b}}^{R}$ and arbitrary global parity-check equations over $\mathbb{F}_{q^{m}}$. Fix $q, R, r, c$ with $1 \leqslant r < R$ and $c \geqslant 1$, and set $\mathcal{C}_{i} = \mathcal{L}_{i} \otimes_{\mathbb{F}_{q^{b}}} \mathbb{F}_{q^{m}}$ and $\mathcal{C}_{\mathrm{loc}} = \prod_{i = 1}^{\ell} \mathcal{C}_{i}$. Recall that $\ell_{\max}(b, m)$ is the largest $\ell$ for which some such $\mathcal{C}_{\mathrm{loc}}$ contains an optimal $[\ell R, \ell r - c, d^{*}]$ code over $\mathbb{F}_{q^{m}}$.

\subsection{An upper bound from subspace subcodes}\label{subsec:subspace-converse}

For a repair group $i$ defined over $\mathbb{F}_{q^{b}}$ and a subspace $T \in \operatorname{Gr}_{\mathbb{F}_{q}}(\delta, \mathbb{F}_{q^{b}})$, consider the subspace subcode \cite{gl}
\[
 V_{i}(T) = \mathcal{L}_{i} \cap T^{R}, \qquad p_{i}(T) = \dim_{\mathbb{F}_{q}} V_{i}(T).
\]

\Needspace{10\baselineskip}
\begin{theorem}\label{thm:subspace-converse}
Let $\mathcal{C} \subseteq \mathbb{F}_{q^{m}}^{n}$ have codimension $c \geqslant 1$ in a direct product of $[R, r, \delta]$ local MRD codes, and assume $d_{R}(\mathcal{C}) > \delta$. For every subset $J \subseteq \{1, \ldots, \ell\}$ of repair groups whose local codes are defined over $\mathbb{F}_{q^{b}}$, we have
\begin{equation}\label{eq:subspace-bound}
 mc \geqslant \max_{T \in \operatorname{Gr}_{\mathbb{F}_{q}}(\delta, \mathbb{F}_{q^{b}})} \sum_{i \in J} p_{i}(T) \geqslant |J|\mu, \qquad
 \mu = \frac{R(q^{b} - 1)}{q^{R} - 1}\frac{\genfrac{[}{]}{0pt}{}{R}{\delta}_{q}}{\genfrac{[}{]}{0pt}{}{b}{\delta}_{q}}.
\end{equation}
Consequently, $\ell_{\max}(b, m) \leqslant A_{2} m q^{ab}$ for a constant $A_{2} = A_{2}(q, R, r, c) > 0$. At fixed $q, b, R, r, c$, any optimal family with all local parity checks over $\mathbb{F}_{q^{b}}$ satisfies $m = \Omega(\ell)$.
\end{theorem}

\begin{proof}
Fix $T \in \operatorname{Gr}_{\mathbb{F}_{q}}(\delta, \mathbb{F}_{q^{b}})$. Extending each element of $\prod_{i \in J} V_{i}(T)$ by zeros outside $J$ yields vectors whose entries all lie in $T$, and which therefore have rank weight at most $\delta$. Because $d_{R}(\mathcal{C}) > \delta$, the global syndrome map into $\mathbb{F}_{q^{m}}^{c}$ must be injective on $\prod_{i \in J} V_{i}(T)$. Comparing $\mathbb{F}_{q}$-dimensions gives the first inequality in \eqref{eq:subspace-bound}.

Now fix a local code $\mathcal{L}_{i} \subseteq \mathbb{F}_{q^{b}}^{R}$. Each $\delta$-dimensional rank support in $\mathbb{F}_{q}^{R}$ is cut out by $R - \delta = r - 1$ independent $\mathbb{F}_{q}$-linear equations; by the MRD property of $\mathcal{L}_{i}$, these equations leave a unique one-dimensional $\mathbb{F}_{q^{b}}$-subspace of $\mathcal{L}_{i}$. Each of its $q^{b} - 1$ nonzero codewords has exact rank weight $\delta$, and its coordinates span a unique $T \in \operatorname{Gr}_{\mathbb{F}_{q}}(\delta, \mathbb{F}_{q^{b}})$. Counting all codewords of rank weight $\delta$ in $\mathcal{L}_{i}$ in two ways yields
\begin{equation}\label{eq:wt-delta-count}
 \sum_{T \in \operatorname{Gr}_{\mathbb{F}_{q}}(\delta, \mathbb{F}_{q^{b}})} \bigl(q^{p_{i}(T)} - 1\bigr) = (q^{b} - 1)\genfrac{[}{]}{0pt}{}{R}{\delta}_{q}.
\end{equation}
Choose an $\mathbb{F}_{q}$-basis of $T$ and view $V_{i}(T)$ as a linear space of $\delta \times R$ matrices over $\mathbb{F}_{q}$. Every nonzero matrix in $V_{i}(T)$ has rank $\delta$, so two distinct elements cannot share the same first row; in particular $0 \leqslant p_{i}(T) \leqslant R$. Since the function $t \mapsto q^{t} - 1$ is convex on $[0, R]$, it lies below its secant line on that interval:
\[
 p_{i}(T) \geqslant \frac{R}{q^{R} - 1}\bigl(q^{p_{i}(T)} - 1\bigr).
\]
Summing this inequality over all $T \in \operatorname{Gr}_{\mathbb{F}_{q}}(\delta, \mathbb{F}_{q^{b}})$, substituting \eqref{eq:wt-delta-count}, and dividing by $\genfrac{[}{]}{0pt}{}{b}{\delta}_{q}$ shows that the average of $p_{i}(T)$ is at least $\mu$. Summing over $i \in J$, some $T$ attains the second inequality in \eqref{eq:subspace-bound}. Finally, the bounds $\genfrac{[}{]}{0pt}{}{b}{\delta}_{q} \leqslant q^{b\delta}$ and $q^{b} - 1 \geqslant q^{b}/2$ give
\[
 \mu \geqslant C_{0} q^{-ab}, \qquad
 C_{0} = \frac{R}{2(q^{R} - 1)}\genfrac{[}{]}{0pt}{}{R}{\delta}_{q},
\]
and hence $\ell \leqslant (c/C_{0}) m q^{ab}$ by \eqref{eq:subspace-bound}.
\end{proof}

If all local parity checks lie over $\mathbb{F}_{q^{b}}$ and $m = O(\log_{q}\ell)$, then $b \geqslant (\log_{q}\ell - \log_{q} m - O(1))/a$, so $m/b$ remains bounded.

\subsection{Counting codewords by the increase in rank}\label{subsec:tradeoff-main}

Draw $z \in \mathbb{F}_{q^{b}}^{R}$ uniformly at random among $\mathbb{F}_{q}$-linearly independent $R$-tuples. Put $H(z) = M_{a}(z)$, $\mathcal{L}(z) = \ker H(z) \subseteq \mathbb{F}_{q^{b}}^{R}$, and $\mathcal{C}(z) = \mathcal{L}(z) \otimes_{\mathbb{F}_{q^{b}}} \mathbb{F}_{q^{m}}$. Write $u_{+} = \max(u, 0)$.

\begin{lemma}\label{lem:rank-gain}
Fix an $\mathbb{F}_{q}$-subspace $T \subseteq \mathbb{F}_{q^{m}}$ with $\dim_{\mathbb{F}_{q}}(T) \leqslant w$. For $0 \leqslant v \leqslant R$, the expected number of nonzero vectors $x \in \mathcal{C}(z)$ with
\[
 \dim_{\mathbb{F}_{q}}\bigl(T + \operatorname{span}_{\mathbb{F}_{q}}\{x_{1}, \ldots, x_{R}\}\bigr) - \dim_{\mathbb{F}_{q}}(T) = v
\]
is at most $D\, q^{m(v - a)_{+} - b(a - v)_{+}}$, where $D$ depends only on $(q, R, w)$.
\end{lemma}

\begin{proof}
Choose $A \in \operatorname{GL}_{R}(\mathbb{F}_{q})$ so that the last $R - v$ entries $y$ of $x' = xA$ lie in $T$ and the first $v$ entries are $\mathbb{F}_{q}$-independent modulo $T$. There are $|\operatorname{GL}_{R}(\mathbb{F}_{q})|$ choices of $A$ and at most $q^{w(R - v)}$ choices of $y$. Replacing $x$ by $xA$ transforms $H(z)$ to $H(z(A^{-1})^{\top})$, preserving the uniform distribution on $\mathbb{F}_{q}$-independent tuples in $\mathbb{F}_{q^{b}}^{R}$.

For $v \geqslant a$, the first $v$ columns of $H(z)$ have rank $a$ over $\mathbb{F}_{q^{m}}$, so each fixed $y$ has $q^{m(v - a)}$ solutions in $\mathcal{C}(z)$.

Now let $v < a$. The first $v$ columns of $H(z)$ have rank $v$, so each $y$ has at most one completion and necessarily $y \neq 0$. Expand $y$ in an $\mathbb{F}_{q^{b}}$-basis of $\mathbb{F}_{q^{m}}$ and fix a nonzero coordinate $y' \in \mathbb{F}_{q^{b}}^{R - v}$. Because $H(z)$ has entries in $\mathbb{F}_{q^{b}}$, a completion of $y$ over $\mathbb{F}_{q^{m}}$ induces a completion $u \in \mathcal{L}(z) \subseteq \mathbb{F}_{q^{b}}^{R}$ of $y'$. Among the $q^{bv}$ vectors $u \in \mathbb{F}_{q^{b}}^{R}$ ending in $y'$, none of rank weight at most $a$ belongs to $\mathcal{L}(z)$. For each remaining $u$, applying $\sigma^{-i}$ to row $i$ of $H(z)u^{\top} = 0$ gives
\begin{equation}\label{eq:z-lin-sys}
 \sum_{l = 1}^{R} u_{l}^{[-i]} z_{l} = 0 \qquad (0 \leqslant i < a).
\end{equation}
The $a$ independent $\mathbb{F}_{q^{b}}$-linear equations \eqref{eq:z-lin-sys} hold for a fraction $q^{-ab}$ of all $z \in \mathbb{F}_{q^{b}}^{R}$. Since $b \geqslant R$, a uniform tuple in $\mathbb{F}_{q^{b}}^{R}$ is $\mathbb{F}_{q}$-independent with probability
\begin{equation}\label{eq:indep-prob}
 \prod_{i = 0}^{R - 1} (1 - q^{i - b}) \geqslant \prod_{l \geqslant 1} (1 - q^{-l}) =: \kappa_{q}^{-1}.
\end{equation}
By \eqref{eq:z-lin-sys} and \eqref{eq:indep-prob}, conditioning on $\mathbb{F}_{q}$-independence and summing over the $q^{bv}$ candidates $u$ bounds the completion probability by $\kappa_{q} q^{b(v - a)}$. Multiplying by $|\operatorname{GL}_{R}(\mathbb{F}_{q})| q^{w(R - v)}$ completes the proof.
\end{proof}

\begin{lemma}\label{lem:g-group-count}
Let $c = jr + s$ ($0 \leqslant s < r$) and $w = c + (j + 1)a$. On $g \geqslant 1$ repair groups with independent uniform $\mathbb{F}_{q}$-independent tuples $z^{(i)} \in \mathbb{F}_{q^{b}}^{R}$, the expected number of words in $\prod_{i = 1}^{g} \mathcal{C}(z^{(i)})$ of rank weight at most $w$ that are nonzero on every group is at most
\[
 D_{1}^{g}\, q^{mc - ab(g - j - 1)_{+}},
\]
where $D_{1}$ depends only on $(q, R, w)$.
\end{lemma}

\begin{proof}
Let $v_{i}$ be the increase in rank contributed by group $i$. For fixed $v_{1}, \ldots, v_{g}$ with $\sum_{i = 1}^{g} v_{i} \leqslant w$, set
\[
 p = \sum_{i = 1}^{g} (v_{i} - a)_{+}, \qquad
 u = \sum_{i = 1}^{g} (a - v_{i})_{+}, \qquad
 g_{+} = |\{i : v_{i} > a\}|.
\]
Conditioning group by group in Lemma~\ref{lem:rank-gain} bounds the expected count for this tuple by $D^{g} q^{mp - bu}$. Each positive term in $p$ is at most $r$, and each of the $g_{+}$ groups with $v_{i} > a$ contributes $a$ before adding to $p$. Therefore
\begin{equation}\label{eq:p-bound}
 p \leqslant \min\{rg_{+}, w - ag_{+}\} \leqslant c,
\end{equation}
using $rg_{+}$ for $g_{+} \leqslant j$ and $w - ag_{+}$ for $g_{+} \geqslant j + 1$. From \eqref{eq:p-bound} we obtain $q^{mp - bu} \leqslant q^{mc}$. Since $p - u = \sum_{i = 1}^{g} v_{i} - ag \leqslant c + (j + 1 - g)a$ and $b \leqslant m$, we also have
\begin{equation}\label{eq:qbu-bound}
 q^{mp - bu} = q^{mc} q^{(b - m)(c - p)} q^{b(p - u - c)} \leqslant q^{mc - ab(g - j - 1)}.
\end{equation}
Taking the smaller of $q^{mc}$ and \eqref{eq:qbu-bound} and summing over the at most $(R + 1)^{g}$ tuples $(v_{1}, \ldots, v_{g})$ gives the bound with $D_{1} = (R + 1)D$.
\end{proof}

Fix $q, R, r, C$ with $1 \leqslant r < R$ and $C \geqslant 1$, and set
\[
 J = \lfloor C/r\rfloor, \qquad W = C + (J + 1)a, \qquad h = m/b.
\]
To make the construction deterministic in polynomial time, we treat the regimes $h < 2W$ and $h \geqslant 2W$ separately. When $h < 2W$, the field size $q^{m}$ is polynomial in the target number of groups $N$, so conditional expectations can be computed directly via syndrome convolutions on $\mathbb{F}_{q^{m}}^{c}$ (Lemma~\ref{lem:bounded-h}). When $h \geqslant 2W$, the field $\mathbb{F}_{q^{m}}$ is too large for tables indexed by $\mathbb{F}_{q^{m}}^{c}$; instead we bound the total number of low-rank words over $\mathbb{F}_{q^{b}}$ strictly below $q^{m}$, construct a single vector $\lambda \in \mathbb{F}_{q^{m}}^{NR}$ nonorthogonal to all of them, and use $C$ consecutive $q^{b}$-Moore shifts of $\lambda$ (Lemma~\ref{lem:large-h}).

\begin{lemma}\label{lem:bounded-h}
There exist constants $\eta_{1} > 0$ and $m_{1}$ depending only on $(q, R, r, C)$ such that for every $m \geqslant m_{1}$ and $R \leqslant b \mid m$ with $h < 2W$, one can compute deterministically in time $\operatorname{poly}(N_{0})$ local Moore parity-check matrices over $\mathbb{F}_{q^{b}}$ and a $C \times N_{0}R$ global parity-check matrix over $\mathbb{F}_{q^{m}}$ on at least
\[
 N_{0} = \begin{cases}
 \eta_{1} m q^{ab}, & J = 0, \\
 \eta_{1} \min\{q^{m/J}, m q^{ab}\}, & J \geqslant 1
 \end{cases}
\]
repair groups, so that for every subset of $\ell$ groups and every prefix $1 \leqslant c \leqslant C$ with $\ell r > c$, the resulting code is optimal.
\end{lemma}

\begin{proof}
Draw $N$ independent uniform $\mathbb{F}_{q}$-independent tuples $z^{(i)} \in \mathbb{F}_{q^{b}}^{R}$ and a $C \times NR$ global parity-check matrix $H_{\mathrm{glob}} = (H_{1} \mid \cdots \mid H_{N})$ uniformly over $\mathbb{F}_{q^{m}}$. For each $1 \leqslant c \leqslant C$ ($j = \lfloor c/r\rfloor$, $w = c + (j + 1)a$), let $Z_{c}$ count the one-dimensional $\mathbb{F}_{q^{m}}$-subspaces in $\prod_{i = 1}^{N} \mathcal{C}(z^{(i)})$ of rank weight at most $w$ lying in the kernel of the first $c$ rows of $H_{\mathrm{glob}}$. Each nonzero word survives with probability $q^{-mc}$, and each one-dimensional subspace contains $q^{m} - 1$ nonzero words sharing the same rank weight and group support. Splitting the sum in Lemma~\ref{lem:g-group-count} at $g = j + 1$ and using $\binom{N}{j + 1 + t} \leqslant N^{j + 1 + t}/t!$ gives
\begin{equation}\label{eq:ezc-bound}
 \mathbb{E} Z_{c} \leqslant \frac{1}{q^{m} - 1}\sum_{g = 1}^{N}\binom{N}{g} D_{1}^{g} q^{-ab(g - j - 1)_{+}}
 \leqslant D_{2}\, \frac{N^{j + 1}}{q^{m}}\exp\bigl(D_{1}N q^{-ab}\bigr)
\end{equation}
for a constant $D_{2} = D_{2}(q, R, r, C)$. By \eqref{eq:ezc-bound}, we have $\mathbb{E}\sum_{c = 1}^{C} Z_{c} < N/2$ whenever
\[
 CD_{2}\, \frac{N^{J}}{q^{m}}\exp\bigl(D_{1}N q^{-ab}\bigr) < \frac{1}{2}.
\]
Set $N = \lfloor\epsilon m q^{ab}\rfloor$ if $J = 0$ and $N = \lfloor\epsilon\min\{q^{m/J}, m q^{ab}\}\rfloor$ if $J \geqslant 1$. If $J \geqslant 1$ and $h \leqslant aJ$, then $q^{m/J} = q^{bh/J} \leqslant q^{ab}$, so the left-hand side is at most $CD_{2}\epsilon^{J}\exp(D_{1}\epsilon) < 1/2$ for small $\epsilon > 0$. If $J = 0$ or $h > aJ$, then $h \geqslant aJ + 1$ and $m - abJ \geqslant m/(aJ + 1)$, yielding
\[
 \frac{N^{J}}{q^{m}}\exp\bigl(D_{1}N q^{-ab}\bigr)
 \leqslant (\epsilon m)^{J} q^{-m/(aJ + 1)}\exp(D_{1}\epsilon m).
\]
This tends to $0$ uniformly in $b$ once $D_{1}\epsilon < (\ln q)/(2(aJ + 1))$.

We derandomize this construction by fixing the group data $(z^{(i)}, H_{i})$ ($H_{i} \in \mathbb{F}_{q^{m}}^{C\times R}$) for $i = 1, \ldots, N$ sequentially so that the conditional expectation of $\sum_{c = 1}^{C} Z_{c}$ never increases. For a fixed $1 \leqslant c \leqslant C$ and an $\mathbb{F}_{q}$-subspace $T \subseteq \mathbb{F}_{q^{m}}$ with $\dim_{\mathbb{F}_{q}}(T) \leqslant w$, let $H_{i, c}$ consist of the first $c$ rows of $H_{i}$. For each already fixed group $i$, compute the syndrome table
\begin{equation}\label{eq:ai-table}
 A_{i}(s) = \#\bigl\{x \in \mathcal{C}(z^{(i)}) \cap T^{R} : H_{i, c} x^{\top} = s\bigr\} \qquad (s \in \mathbb{F}_{q^{m}}^{c}),
\end{equation}
and for each unfixed group take the expected table averaged over uniform choices of $(z^{(i)}, H_{i})$. Performing $N - 1$ convolutions of the tables \eqref{eq:ai-table} on $\mathbb{F}_{q^{m}}^{c}$ gives the expected count
\begin{equation}\label{eq:at-conv}
 A(T) = \sum_{s_{1} + \cdots + s_{N} = 0}\prod_{i = 1}^{N} A_{i}(s_{i}).
\end{equation}
By inclusion--exclusion over subspaces $U \subseteq T$ in order of increasing dimension, we obtain the exact-span counts $D(T)$ and the conditional expectation:
\begin{equation}\label{eq:incl-excl}
 \begin{aligned}
 D(0) &= 1, \qquad
 D(T) = A(T) - \sum_{U \subsetneq T} D(U), \\
 \mathbb{E}[Z_{c} \mid \text{fixed blocks}] &= \frac{1}{q^{m} - 1}\sum_{0 < \dim_{\mathbb{F}_{q}}(T) \leqslant w} D(T).
 \end{aligned}
\end{equation}
At step $i$, test all candidates for $(z^{(i)}, H_{i})$ and choose one minimizing the sum of \eqref{eq:incl-excl} over $1 \leqslant c \leqslant C$. Once all $N$ groups are fixed, trace the nonzero terms at syndrome $0$ in \eqref{eq:at-conv} to list all one-dimensional subspaces of rank weight at most $w$ in the kernel. Deleting one active repair group from each such subspace leaves at least $N/2$ surviving groups, on which every prefix $1 \leqslant c \leqslant C$ on any $\ell$ groups has no nonzero codeword of rank weight at most $w$. Optimality follows from the strict monotonicity of \eqref{eq:bound}. Since $h < 2W$, we have $q^{m} = N^{O(1)}$, so the entire search runs in time $\operatorname{poly}(N)$.
\end{proof}

\begin{lemma}\label{lem:large-h}
There exist constants $\eta_{2} > 0$ and $m_{2}$ depending only on $(q, R, r, C)$ such that for every $m \geqslant m_{2}$ and $R \leqslant b \mid m$ with $h \geqslant 2W$, one can construct deterministically in time $\operatorname{poly}(N, m)$ local Moore parity-check matrices over $\mathbb{F}_{q^{b}}$ and $C$ consecutive $q^{b}$-Moore global parity-check rows over $\mathbb{F}_{q^{m}}$ on $N = \lfloor\eta_{2} m q^{ab}\rfloor$ repair groups whose restrictions to any $\ell$ groups and any prefix $1 \leqslant c \leqslant C$ ($\ell r > c$) are optimal.
\end{lemma}

\begin{proof}
Set $N = \lfloor\epsilon m q^{ab}\rfloor$ and $v = \min(W, b)$. For $T \in \operatorname{Gr}_{\mathbb{F}_{q}}(v, \mathbb{F}_{q^{b}})$, define
\begin{equation}\label{eq:vt-def}
 V_{T} = \prod_{i = 1}^{N}\bigl(\mathcal{L}(z^{(i)}) \cap T^{R}\bigr).
\end{equation}
Applying Lemma~\ref{lem:rank-gain} at $v = 0$ gives
\begin{equation}\label{eq:vt-exp}
 \mathbb{E}\sum_{T \in \operatorname{Gr}_{\mathbb{F}_{q}}(v, \mathbb{F}_{q^{b}})}(|V_{T}| - 1)
 \leqslant q^{Wb}\exp\bigl(DN q^{-ab}\bigr) \leqslant q^{m/2 + (D\epsilon/\ln q)m} < q^{m}
\end{equation}
for small $\epsilon > 0$. Using the product structure of \eqref{eq:vt-def}, we fix $z^{(1)}, \ldots, z^{(N)}$ sequentially so that the sum in \eqref{eq:vt-exp} stays strictly below $q^{m}$.

We next choose $\lambda = (\lambda_{1}, \ldots, \lambda_{NR}) \in \mathbb{F}_{q^{m}}^{NR}$ one coordinate at a time so that $\lambda x^{\top} \neq 0$ for every nonzero $x \in \bigcup_{T} V_{T}$. At position $i$, each $T$ and $t \in T \setminus \{0\}$ defines an affine $\mathbb{F}_{q}$-subspace
\begin{equation}\label{eq:forb-aff}
 A_{T, t} = \Bigl\{ - t^{-1}\sum_{j < i}\lambda_{j} x_{j} : x \in V_{T}, \ x_{i} = t, \ x_{j} = 0 \ (j > i)\Bigr\}.
\end{equation}
Let $\mathcal{A}$ be the family of nonempty sets in \eqref{eq:forb-aff}; then $\sum_{A \in \mathcal{A}}|A| < q^{m}$. Starting from $S = \mathbb{F}_{q^{m}}$ with
\[
 \rho(S) = \frac{1}{|S|}\sum_{A \in \mathcal{A}} |A \cap S| < 1,
\]
we fix the $m$ coordinates of $\lambda_{i}$ over $\mathbb{F}_{q}$ one by one, each time replacing $S$ by one of its $q$ affine hyperplanes minimizing $\rho$. After $m$ steps we have $|S| = 1$ and $\rho(S) = 0$, so $\lambda_{i}$ lies outside every $A \in \mathcal{A}$. Since $q^{b} = \operatorname{poly}(N)$, this runs in time $\operatorname{poly}(N, m)$.

Impose the $C$ global parity-check rows $\lambda, \lambda^{[b]}, \ldots, \lambda^{[(C - 1)b]}$. For $1 \leqslant c \leqslant C$ and any $w$-dimensional $\mathbb{F}_{q}$-subspace $U \subseteq \mathbb{F}_{q}^{NR}$, set
\[
 D_{U} = (U \otimes_{\mathbb{F}_{q}} \mathbb{F}_{q^{b}}) \cap \prod_{i = 1}^{N} \mathcal{L}(z^{(i)}), \qquad
 s_{0} = \dim_{\mathbb{F}_{q^{b}}}(D_{U}).
\]
If $s_{0} \geqslant c + 1$, then Lemma~\ref{lem:local-product} gives $w \geqslant c + 1 + a\lceil(c + 1)/r\rceil = w + 1$, a contradiction. Hence $s_{0} \leqslant c$. Every nonzero word in $D_{U}$ has rank weight at most $W$ and lies in some $V_{T}$, so $x \mapsto \lambda x^{\top}$ is $\mathbb{F}_{q^{b}}$-injective on $D_{U}$. Its values on an $\mathbb{F}_{q^{b}}$-basis of $D_{U}$ are therefore $\mathbb{F}_{q^{b}}$-linearly independent. Consequently, the first $c$ $q^{b}$-Moore rows have rank $s_{0}$ on $D_{U}$, and hence on $(U \otimes_{\mathbb{F}_{q}} \mathbb{F}_{q^{m}}) \cap \prod_{i = 1}^{N} \mathcal{C}(z^{(i)})$. Optimality on any $\ell$ repair groups follows by zero padding.
\end{proof}

\Needspace{10\baselineskip}
\begin{theorem}\label{thm:tradeoff}
Fix $q, R, r$ ($1 \leqslant r < R$) and $C \geqslant 1$, and set $J = \lfloor C/r\rfloor$. There exist constants $\eta > 0$ and $m_{0}$ depending only on $(q, R, r, C)$ such that for every $m \geqslant m_{0}$ and $R \leqslant b \mid m$, there exist local Moore parity-check matrices over $\mathbb{F}_{q^{b}}$ and a $C$-row global parity-check matrix over $\mathbb{F}_{q^{m}}$ on at least
\begin{equation}\label{eq:tradeoff-general}
 \begin{cases}
 \eta\, m q^{ab}, & J = 0, \\
 \eta \min\{q^{m/J}, \ m q^{ab}\}, & J \geqslant 1
 \end{cases}
\end{equation}
repair groups, with the property that for any $\ell$ of these groups and any $1 \leqslant c \leqslant C$ with $\ell r > c$, the restricted local parity checks and first $c$ global parity checks define an optimal $[\ell R, \ell r - c, d^{*}]$ code over $\mathbb{F}_{q^{m}}$. Given field presentations, embeddings, and power bases, the parity-check matrices for $\ell$ groups can be computed deterministically in time $\operatorname{poly}(\ell, m)$ at fixed $(q, R, r, C)$.
\end{theorem}

\begin{proof}
Set $\eta = \min(\eta_{1}, \eta_{2})$ and $m_{0} = \max(m_{1}, m_{2})$. Lemmas~\ref{lem:bounded-h} and~\ref{lem:large-h} establish \eqref{eq:tradeoff-general} and run in time $\operatorname{poly}(\ell, m)$ whenever $q^{b} = \operatorname{poly}(\ell)$.

Suppose $q^{b}$ is not polynomial in $\ell$. Choose $b' = O(\log_{q}(\ell + 2))$ so that Lemma~\ref{lem:large-h} at $m' = 2Wb'$ constructs $\ell$ groups in time $\operatorname{poly}(\ell)$. Express each auxiliary local evaluation point and global parity-check entry as a polynomial in $\mathbb{F}_{q}[Y]_{< m'}$, evaluate at a generator of $\mathbb{F}_{q^{b}}/\mathbb{F}_{q}$, and recompute the local Moore matrices. Because $\sum_{i = 0}^{R - 1} q^{i} \leqslant 2q^{R - 1}$ and $W \geqslant 2$, every nonzero $w \times w$ minor in Lemma~\ref{lem:check-test} and every local $R$-independence determinant has polynomial degree at most
\begin{equation}\label{eq:spec-deg}
 W q^{R - 1}(m' - 1).
\end{equation}
If $b$ exceeds \eqref{eq:spec-deg}, none of these polynomials can vanish at the generator. Otherwise $q^{b} = \operatorname{poly}(\ell + 2)$, and Lemmas~\ref{lem:bounded-h} and~\ref{lem:large-h} apply directly.
\end{proof}

\Needspace{8\baselineskip}
\begin{corollary}\label{cor:tradeoff-order}
Fix $q, R, r, c$ with $1 \leqslant r < R$ and $c \geqslant 1$, and write $j = \lfloor c/r\rfloor$.
\begin{enumerate}
\item Whenever $h = m/b > aj$ (with $m \geqslant m_{0}$ and $R \leqslant b \mid m$),
\begin{equation}\label{eq:cor-mbm}
 \ell_{\max}(b, m) = \Theta_{q, R, r, c}\bigl(m q^{ab}\bigr)
\end{equation}
uniformly in $b$ and $m$, where the upper bound holds for arbitrary local MRD codes defined over $\mathbb{F}_{q^{b}}$.
\item At $b = m$, the least extension degree $m_{\min}(\ell)$ admitting $\ell$ repair groups satisfies $m_{\min}(\ell) = \Theta(\log_{q}\ell)$ for every $1 \leqslant r < R$ and every fixed $c \geqslant 1$. Specifically,
\begin{equation}\label{eq:exact-mmin}
 \frac{\log_{q}\ell - \log_{q}\log_{q}\ell}{a} - O(1) \leqslant m_{\min}(\ell) \leqslant j\log_{q}\ell + O(1)
 \qquad (j \geqslant 1),
\end{equation}
and for $j = 0$ ($1 \leqslant c < r$) the left-hand side of \eqref{eq:exact-mmin} is exact up to $O(1)$.
\end{enumerate}
\end{corollary}

\begin{proof}
Apply Theorem~\ref{thm:tradeoff} at $C = c$. For $j = 0$, \eqref{eq:tradeoff-general} gives $\eta m q^{ab}$. For $j \geqslant 1$ and $h > aj$, we have $h \geqslant aj + 1$ and therefore
\[
 \frac{m}{j} - ab \geqslant \frac{m}{j(aj + 1)},
\]
so $q^{m/j}$ dominates $m q^{ab}$ uniformly in $b$ for large $m$. Combining this with Theorem~\ref{thm:subspace-converse} yields \eqref{eq:cor-mbm}.

Now set $b = m$. Taking base-$q$ logarithms in $\ell \leqslant A_{2} m q^{am}$ gives
\begin{equation}\label{eq:log-inv}
 am + \log_{q} m \geqslant \log_{q}\ell - O(1).
\end{equation}
For $m \leqslant \log_{q}\ell$, substituting $\log_{q} m \leqslant \log_{q}\log_{q}\ell$ into \eqref{eq:log-inv} yields the lower bound in \eqref{eq:exact-mmin}; for $m > \log_{q}\ell$ it holds directly. Conversely, Theorem~\ref{thm:tradeoff} provides at least $\eta q^{m/j}$ repair groups for $j \geqslant 1$ and $\eta m q^{am}$ repair groups for $j = 0$, proving both upper bounds.
\end{proof}

\section{Systematic local codes and syndrome decoding}\label{sec:log}

Enumerating all $\tau$-dimensional $\mathbb{F}_{q}$-subspaces of $\mathbb{F}_{q^{m}}$ solves the syndrome equations in
\begin{equation}\label{eq:enum-cost}
 \genfrac{[}{]}{0pt}{}{m}{\tau}_{q}\operatorname{poly}(n, m)
\end{equation}
operations over $\mathbb{F}_{q}$. At $m = O(\log n)$ and fixed $\tau$, the cost \eqref{eq:enum-cost} is $\operatorname{poly}(n)$, but it grows exponentially in $m$ when $m$ is large. In this section we construct explicit local codes over $\mathbb{F}_{q^{m}}$ such that every low-rank word in the direct product of the local codes is supported on a bounded number of repair groups. This restricts the global rank conditions to bounded subsets of groups and yields a unique decoder running in time $\operatorname{poly}(n, m)$.

Throughout this section we assume $2 \leqslant r \leqslant R/2$ (so $a = R - r \geqslant r$), $c = \ell r - k \geqslant 1$ with $k \geqslant r$, and $m \geqslant R$.

\subsection{Systematic local generators}\label{subsec:sys-local}

Write $q = p^{f}$ with $p$ prime, and define
\begin{equation}\label{eq:sys-consts}
 e = \begin{cases} 2, & p = 2, \\ 1, & p > 2, \end{cases}
 \qquad b_{0} = p^{e}, \qquad D_{0} = b_{0}^{ra - 1}, \qquad
 E_{0} = \sum_{i = 0}^{r - 1} b_{0}^{ai + a - r + i}.
\end{equation}
To each element $z \in \mathbb{F}_{q^{m}}$ we associate the $r \times R$ systematic generator matrix
\begin{equation}\label{eq:systematic-local}
 [I_{r} \mid X(z)], \qquad X(z)_{i, j} = z^{\, b_{0}^{ai + j}}
 \qquad (0 \leqslant i < r, \ 0 \leqslant j < a).
\end{equation}

\begin{lemma}\label{lem:normal-local}
If $m > 2E_{0}$ and $z \in \mathbb{F}_{q^{m}}$ is normal over $\mathbb{F}_{p}$, then \eqref{eq:systematic-local} generates an $[R, r, \delta]$ MRD code.
\end{lemma}

\begin{proof}
Treat the entries of $X$ first as independent indeterminates. Up to sign, the $r \times r$ minors of $[I_{r} \mid X]$ are $1$ and the square minors of $X$. Each monomial appearing in a square minor determines its exact row and column indices, so distinct $r$-minors have pairwise disjoint monomial supports. Under the specialization $X_{i, j} = Z^{b_{0}^{ai + j}}$, the base-$b_{0}$ expansion of the exponent ensures that distinct monomials map to distinct powers of $Z$.

Because $a \geqslant r$, every partial matching extends to all $r$ rows, and the largest exponent is attained on the last $r$ columns. Whenever $i < i'$ and $j < j'$, uncrossing a pair of entries raises the exponent by
\[
 (b_{0}^{ai'} - b_{0}^{ai})(b_{0}^{j'} - b_{0}^{j}) > 0,
\]
so the maximum degree is $E_{0}$ in \eqref{eq:sys-consts}. Since $z$ is normal over $\mathbb{F}_{p}$, we have $[\mathbb{F}_{q}(z) : \mathbb{F}_{q}] = m > E_{0}$, so the evaluated $r$-minors are linearly independent over $\mathbb{F}_{q}$. By the Cauchy--Binet formula, for every rank-$r$ matrix $A \in \mathbb{F}_{q}^{R\times r}$, the determinant $\det([I_{r} \mid X(z)]A)$ is a nontrivial $\mathbb{F}_{q}$-linear combination of these minors and is therefore nonzero.
\end{proof}

We now assign a separate parameter $z_{i} \in \mathbb{F}_{q^{m}}$ to each repair group $i = 1, \ldots, \ell$. With indeterminate matrices $X_{i}$, group $i$ encodes its information vector $y_{i} \in \mathbb{F}_{q^{m}}^{r}$ as $(y_{i}^{\top}, y_{i}^{\top}X_{i})^{\top}$, with local parity-check matrix $H_{i} = [ - X_{i}^{\top} \mid I_{a}]$. Given an evaluation vector $\gamma \in \mathbb{F}_{q^{m}}^{\ell r}$, we impose the global parity-check equations
\begin{equation}\label{eq:outer}
 Ay = 0, \qquad A = M_{c}(\gamma), \qquad
 y = (y_{1}^{\top}, \ldots, y_{\ell}^{\top})^{\top}.
\end{equation}

\subsection{Rank conditions on few repair groups}\label{subsec:few-groups}

Consider a $v$-dimensional rank support contained in $j$ repair groups, with basis matrix $B \in \mathbb{F}_{q}^{jR\times v}$. Let $S \in \mathbb{F}_{q}^{jr\times v}$ be the submatrix formed by the information rows of $B$, and set $P = \operatorname{diag}(H_{i})B$, using only the $j$ groups in question. In the following lemma and its proof, $\gamma$ denotes the restriction of the vector in \eqref{eq:outer} to the $jr$ information positions of these groups, in the same order as the rows of $S$. Since $Sx = 0$ and $Px = 0$ imply $Bx = 0$, the block matrix $\binom{P}{S}$ has full column rank $v$ over the rational function field in the entries of the $X_{i}$.

\begin{lemma}\label{lem:prescribed-moore}
Let $d_{0} = \operatorname{rank} P$, $t_{0} = v - d_{0}$, and $t_{1} = \min(c, t_{0})$. If the entries of $\gamma$ on these $j$ repair groups are linearly independent over $\mathbb{F}_{q}$, then
\begin{equation}\label{eq:stacked-rk}
 \operatorname{rank}\begin{pmatrix} P \\ M_{c}(\gamma)S \end{pmatrix} = d_{0} + t_{1}.
\end{equation}
Under \eqref{eq:systematic-local}, there is a nonzero polynomial of degree at most $vD_{0}$ whose nonvanishing preserves \eqref{eq:stacked-rk}.
\end{lemma}

\begin{proof}
Select $d_{0}$ linearly independent rows of $P$ and extend them to a $v \times v$ nonsingular matrix using $t_{0}$ rows of $S$. Partition those $t_{0}$ rows of $S$ into a block $E_{1}$ of $t_{0} - t_{1}$ rows and a block $S_{I}$ of $t_{1}$ rows. Every indeterminate entry of the $X_{i}$ appears in at most one row of $P$. Expanding this nonzero $v \times v$ determinant along the $d_{0}$ rows of $P$, we obtain a monomial whose coefficient in $\mathbb{F}_{q}$ is
\begin{equation}\label{eq:det-n0}
 \det\begin{pmatrix} N_{0} \\ S_{I} \end{pmatrix} \neq 0,
\end{equation}
where $N_{0}$ consists of the $\mathbb{F}_{q}$-constant rows selected from $P$ together with $E_{1}$. Let $T \in \mathbb{F}_{q}^{v\times t_{1}}$ have columns forming a basis of $\ker N_{0}$. By \eqref{eq:det-n0}, the square matrix $S_{I}T$ is nonsingular, so $\operatorname{rank}_{\mathbb{F}_{q}}(ST) = t_{1}$.

Now replace the block $S_{I}$ by the $t_{1}$ rows of $M_{t_{1}}(\gamma)S$. Up to a nonzero scalar in $\mathbb{F}_{q}$, the same monomial in the determinant expansion acquires the coefficient
\begin{equation}\label{eq:det-moore-st}
 \det\bigl(M_{t_{1}}(\gamma)ST\bigr) = \det M_{t_{1}}(\gamma ST).
\end{equation}
Since the entries of $\gamma$ on the $j$ groups are $\mathbb{F}_{q}$-independent, the Moore determinant \eqref{eq:det-moore-st} is nonzero (and empty if $t_{1} = 0$). Removing the $t_{0} - t_{1}$ rows of $E_{1}$ lowers the rank from $v$ by at most $t_{0} - t_{1}$, so the remaining block matrix has rank at least $d_{0} + t_{1} = \min(v, d_{0} + c)$, matching the upper bound. Under \eqref{eq:systematic-local}, distinct monomials within each group receive distinct base-$b_{0}$ exponents, yielding a nonzero polynomial of degree at most $d_{0}D_{0} \leqslant vD_{0}$. Because specialization cannot increase $\operatorname{rank} P$, any specialization at which this polynomial does not vanish preserves \eqref{eq:stacked-rk}.
\end{proof}

For $v \leqslant w = d^{*} - 1$, Lemma~\ref{lem:local-product} gives $t_{0} = \dim\ker P \leqslant c$ (otherwise $v \geqslant c + 1 + a\lceil(c + 1)/r\rceil = w + 1$). Thus $t_{1} = t_{0}$, and Lemma~\ref{lem:prescribed-moore} gives full column rank $v$.

\subsection{Vanishing on a repair group and choice of local codes}\label{subsec:zero-group}

Set $h_{0} = \lceil w/a\rceil$ and assume $h_{0} \leqslant \ell$. On any $h_{0}$ repair groups, let $B$ be a basis matrix of a $w$-dimensional rank support and $P = \operatorname{diag}(H_{i})B$ its generic local parity-check matrix.

\begin{lemma}\label{lem:zero-group}
Over the rational function field in the entries of the $X_{i}$, at least one group projection of $B\ker P$ vanishes identically. Under the specialization \eqref{eq:systematic-local}, there is a nonzero polynomial of degree at most $h_{0}aD_{0}$ whose nonvanishing preserves this property.
\end{lemma}

\begin{proof}
Suppose to the contrary that there exists $x \in \ker P$ with $B_{i}x \neq 0$ for every $1 \leqslant i \leqslant h_{0}$, and normalize one entry of $x$ to $1$. Write each block as $B_{i}x = (u_{i}^{\top}, v_{i}^{\top})^{\top}$ with $u_{i}$ of length $r$ and $v_{i}$ of length $a$. Since $Px = 0$ reads $v_{i} = X_{i}^{\top}u_{i}$, the condition $B_{i}x \neq 0$ implies $u_{i} \neq 0$. Choosing an index $l$ with $u_{i, l} \neq 0$, we solve for the $l$-th row of $X_{i}$:
\[
 (X_{i})_{l, j} = \frac{v_{i, j} - \sum_{k \neq l} u_{i, k}(X_{i})_{k, j}}{u_{i, l}}
 \qquad (1 \leqslant j \leqslant a).
\]
Hence all $h_{0}ra$ algebraically independent entries of $X_{1}, \ldots, X_{h_{0}}$ lie in the field generated over $\mathbb{F}_{q}$ by the $w - 1$ remaining entries of $x$ together with $h_{0}(r - 1)a$ entries of the $X_{i}$. Since $h_{0}a \geqslant w$, we have $w - 1 + h_{0}(r - 1)a < h_{0}ra$, contradicting transcendence degree.

Therefore $\ker P = \bigcup_{i = 1}^{h_{0}} (\ker P \cap \ker B_{i})$. Because the ambient field is infinite, $\ker P \subseteq \ker B_{i}$ for some $i$. Let $d_{0} = \operatorname{rank} P$. Then every $(d_{0} + 1)\times(d_{0} + 1)$ minor of $\binom{P}{B_{i}}$ vanishes identically. Keeping one nonzero $d_{0} \times d_{0}$ minor of $P$ nonzero under \eqref{eq:systematic-local} preserves both $\operatorname{rank} P$ and the inclusion $\ker P \subseteq \ker B_{i}$, and this minor has degree at most $d_{0}D_{0} \leqslant h_{0}aD_{0}$.
\end{proof}

Set $J = \min(h_{0} - 1, \ell)$ and $v_{j} = \min(w, jR)$. If the minors of Lemma~\ref{lem:zero-group} remain nonzero for all $w$-dimensional rank supports across every choice of $h_{0}$ repair groups, then for any support $W \subseteq \mathbb{F}_{q}^{n}$ of dimension at most $w$, every local codeword supported in $W$ vanishes outside at most $J$ groups. Assume $\gamma \in \mathbb{F}_{q^{m}}^{\ell r}$ has $\mathbb{F}_{q}$-independent entries on every union of $J$ groups and $\mathbb{F}_{q}$-rank at least $c$ outside every single group. Summing the degree bounds from Lemmas~\ref{lem:prescribed-moore} and~\ref{lem:zero-group} over all supports gives the total degree bound
\begin{equation}\label{eq:degree-budget}
 B_{0} = \sum_{j = 1}^{J}\binom{\ell}{j} v_{j} D_{0}\sum_{v = 1}^{v_{j}}\genfrac{[}{]}{0pt}{}{jR}{v}_{q}
 + \mathbf{1}_{h_{0} \leqslant \ell}\binom{\ell}{h_{0}} h_{0}aD_{0}\genfrac{[}{]}{0pt}{}{h_{0}R}{w}_{q}.
\end{equation}

\Needspace{10\baselineskip}
\begin{theorem}\label{thm:short-degree}
Assume $m \geqslant R$, $m > 2E_{0}$, and that $\mathbb{F}_{q^{m}}$ contains strictly more than $B_{0}$ elements normal over $\mathbb{F}_{p}$. If $\gamma \in \mathbb{F}_{q^{m}}^{\ell r}$ satisfies the two $\mathbb{F}_{q}$-independence conditions above, then there exist normal elements $z_{1}, \ldots, z_{\ell} \in \mathbb{F}_{q^{m}}$ in \eqref{eq:systematic-local} such that \eqref{eq:outer} defines an optimal $[n, k, d^{*}]$ code over $\mathbb{F}_{q^{m}}$ whose local codes are all $[R, r, \delta]$ MRD.
\end{theorem}

\begin{proof}
We select $z_{1}, \ldots, z_{\ell}$ sequentially. Suppose $z_{1}, \ldots, z_{i - 1}$ have been chosen so that every minor polynomial from Lemmas~\ref{lem:prescribed-moore} and~\ref{lem:zero-group} remains nonzero in the remaining variables. For each polynomial involving $z_{i}$, expand it in $z_{i + 1}, \ldots, z_{\ell}$ and pick one nonzero coefficient in $\mathbb{F}_{q^{m}}[z_{i}]$. By \eqref{eq:degree-budget}, the degrees of these univariate polynomials sum to at most $B_{0}$. Because $\mathbb{F}_{q^{m}}$ has more than $B_{0}$ normal elements over $\mathbb{F}_{p}$, there exists a normal element $z_{i} \in \mathbb{F}_{q^{m}}$ at which none of them vanishes.

By Lemma~\ref{lem:normal-local}, every local code is $[R, r, \delta]$ MRD. Since the entries of $\gamma$ outside any single group have $\mathbb{F}_{q}$-rank at least $c$, the corresponding columns of $A = M_{c}(\gamma)$ already span $\mathbb{F}_{q^{m}}^{c}$. Thus $\dim_{\mathbb{F}_{q^{m}}}(\mathcal{C}) = \ell r - c = k$, and every local restriction $\mathcal{C}|_{\Gamma_{i}}$ has full dimension $r$. Finally, if a nonzero word in the direct product of local codes has rank weight at most $w$, the minors preserved from Lemma~\ref{lem:zero-group} confine its support to at most $J$ groups, where Lemma~\ref{lem:prescribed-moore} shows that its global syndrome under \eqref{eq:outer} is nonzero.
\end{proof}

\subsection{Extension degree and polynomial-time construction}\label{subsec:alphabet-size}

In a normal basis over $\mathbb{F}_{p}$, normal elements of $\mathbb{F}_{q^{m}} = \mathbb{F}_{p^{fm}}$ correspond to units in $\mathbb{F}_{p}[Z]/(Z^{fm} - 1)$. Their proportion in $\mathbb{F}_{q^{m}}$ is
\begin{equation}\label{eq:normal-density}
 \nu = \prod_{P \mid Z^{fm} - 1} \bigl(1 - p^{-\deg P}\bigr).
\end{equation}
Since there are at most $p^{j}/j$ monic irreducibles of degree $j$ over $\mathbb{F}_{p}$ and $- \ln(1 - p^{-j}) \leqslant 2p^{-j}$, \eqref{eq:normal-density} gives
\begin{equation}\label{eq:nu-bound}
 - \ln\nu \leqslant 2\sum_{j = 1}^{fm} \frac{1}{j}, \qquad
 \nu \geqslant \frac{\exp(-2)}{(fm)^{2}}.
\end{equation}

\Needspace{8\baselineskip}
\begin{corollary}\label{cor:log-degree}
Fix $q, r, R, c$ with $2 \leqslant r \leqslant R/2$ and $c \geqslant 1$. Optimal $[\ell R, \ell r - c, d^{*}]$ codes over $\mathbb{F}_{q^{m}}$ with $(r, \delta)$-rank locality can be constructed deterministically in time $\operatorname{poly}(n)$ at $m = O(\log n)$. When $d^{*} > 2\delta$, the order $m = \Theta(\log n)$ is best possible among codes with these parameters whose local codes are all $[R, r, \delta]$ MRD.
\end{corollary}

\begin{proof}
Set $b_{1} = \lceil\log_{q}(\ell r)\rceil$ and $L_{0} = \max(rJ, c)$. Choose $\ell r$ distinct elements $t_{i} \in \mathbb{F}_{q^{b_{1}}}$. Any $L_{0}$ Vandermonde columns $(1, t_{i}, \ldots, t_{i}^{L_{0} - 1})^{\top}$ are independent over $\mathbb{F}_{q^{b_{1}}}$ and therefore over $\mathbb{F}_{q}$. Expanding each column in an $\mathbb{F}_{q}$-basis of $\mathbb{F}_{q^{b_{1}}}$ and embedding $\mathbb{F}_{q}^{b_{1}L_{0}} \hookrightarrow \mathbb{F}_{q^{m}}$ defines $\gamma$ whenever $m \geqslant b_{1}L_{0}$. For fixed $q, r, R, c$, \eqref{eq:degree-budget} gives $B_{0} = O(\ell^{h_{0}})$, so we may select $m = O(\log_{q} n)$ satisfying
\[
 m \geqslant \max(R, b_{1}L_{0}), \qquad
 m > 2E_{0}, \qquad
 \frac{q^{m}\exp(-2)}{(fm)^{2}} > B_{0}.
\]
By \eqref{eq:nu-bound}, both the supports in \eqref{eq:degree-budget} and the normal elements of $\mathbb{F}_{q^{m}}$ can be enumerated in time $\operatorname{poly}(n)$, and Theorem~\ref{thm:short-degree} produces the code.

Assume now that $d^{*} > 2\delta$. In each local MRD code, every $\delta$-dimensional rank support determines a unique one-dimensional $\mathbb{F}_{q^{m}}$-subspace of codewords of rank weight $\delta$. Extending each line by zeros outside its repair group, no two distinct lines can share a projective global syndrome in $\mathbb{F}_{q^{m}}^{c}$, since a scaled difference would have rank weight at most $2\delta < d^{*}$. Because $\genfrac{[}{]}{0pt}{}{R}{\delta}_{q} = \genfrac{[}{]}{0pt}{}{R}{r - 1}_{q}$, counting projective syndromes yields
\[
 \ell\genfrac{[}{]}{0pt}{}{R}{r - 1}_{q} \leqslant \frac{q^{mc} - 1}{q^{m} - 1},
\]
whence $m = \Omega(\log n)$ at fixed $c$. Note that $c \geqslant r$ already implies $d^{*} \geqslant 2\delta + r - 1 > 2\delta$.
\end{proof}

\subsection{Unique decoding from local syndromes}\label{subsec:support-decode}

Let $H$ be the full parity-check matrix of $\mathcal{C}$ and $\tau = \lfloor(d^{*} - 1)/2\rfloor$.

\begin{proposition}\label{prop:direct-decoder}
Any parity-check matrix of a code with minimum rank distance $d^{*}$ admits deterministic unique decoding up to rank $\tau$ in $\genfrac{[}{]}{0pt}{}{m}{\tau}_{q}\operatorname{poly}(n, m)$ operations over $\mathbb{F}_{q}$, which is polynomial in $n$ when $m = O(\log n)$ and $\tau$ is fixed.
\end{proposition}

\begin{proof}
Enumerate all $\tau$-dimensional $\mathbb{F}_{q}$-subspaces of $\mathbb{F}_{q^{m}}$ in reduced row-echelon form and solve the resulting $\mathbb{F}_{q}$-linear syndrome system in $n\tau$ unknowns. Any two solutions of rank weight at most $\tau$ differ by rank at most $2\tau < d^{*}$, so the first solution found is unique. At $m = O(\log n)$ and fixed $\tau$, $\genfrac{[}{]}{0pt}{}{m}{\tau}_{q} = O_{q}(q^{\tau m}) = \operatorname{poly}(n)$.
\end{proof}

For the codes of Theorem~\ref{thm:short-degree}, local syndromes eliminate the exponential factor $q^{\tau m}$. Write an error vector $e \in \mathbb{F}_{q^{m}}^{n}$ of rank weight $t \leqslant \tau$ on repair group $i$ as
\begin{equation}\label{eq:err-factor}
 e_{i} = B_{i}\beta, \qquad B_{i} \in \mathbb{F}_{q}^{R\times t}, \qquad \beta = (\beta_{1}, \ldots, \beta_{t})^{\top},
\end{equation}
where $\beta_{1}, \ldots, \beta_{t} \in \mathbb{F}_{q^{m}}$ are $\mathbb{F}_{q}$-independent and the vertical block matrix $B = \bigl(B_{1}^{\top} \mid \cdots \mid B_{\ell}^{\top}\bigr)^{\top} \in \mathbb{F}_{q}^{n\times t}$ has rank $t$. Collecting the local syndromes of \eqref{eq:err-factor} yields
\[
 \begin{pmatrix} H_{1}e_{1} \\ \vdots \\ H_{\ell}e_{\ell} \end{pmatrix} = H_{e}\beta, \qquad
 H_{e} = \begin{pmatrix} H_{1}B_{1} \\ \vdots \\ H_{\ell}B_{\ell} \end{pmatrix}.
\]

\begin{lemma}\label{lem:recover-error}
If $\operatorname{rank}_{\mathbb{F}_{q^{m}}}(H_{e}) = p_{0} < t$, there exists a subset of at most $h_{0} - 1$ repair groups outside of which the error entries span an $\mathbb{F}_{q}$-subspace of dimension at most $\min(p_{0}, t - \delta)$.
\end{lemma}

\begin{proof}
The injection $z \mapsto (B_{i}z)_{i = 1}^{\ell}$ maps $\ker H_{e}$ into the direct product of local codes on a $t$-dimensional rank support ($t \leqslant w$). By Lemma~\ref{lem:zero-group} and the preserved minors, there is a subset $I$ of at most $h_{0} - 1$ groups such that $B_{i}\ker H_{e} = 0$ for all $i \notin I$. Form the block matrix $D$ from the blocks $B_{i}$ ($i \notin I$) and set $b_{1} = \operatorname{rank}_{\mathbb{F}_{q}}(D)$. Since the rows of $D$ annihilate $\ker H_{e}$, we have $b_{1} = \operatorname{rank}_{\mathbb{F}_{q^{m}}}(D) \leqslant \operatorname{rank}_{\mathbb{F}_{q^{m}}}(H_{e}) = p_{0}$. For any nonzero $z \in \ker H_{e}$, the equation $Dz = 0$ implies $\operatorname{wt}_{R}(z) \leqslant t - b_{1}$, while some nonzero $B_{i}z$ is a local codeword of rank weight at least $\delta$, giving $\delta \leqslant t - b_{1}$. Since $\beta_{1}, \ldots, \beta_{t}$ are $\mathbb{F}_{q}$-independent, $b_{1}$ equals the $\mathbb{F}_{q}$-dimension of the span of $D\beta$, i.e., the error values outside $I$.
\end{proof}

\Needspace{10\baselineskip}
\begin{theorem}\label{thm:decoder}
Every code constructed in Theorem~\ref{thm:short-degree} admits a deterministic unique decoder up to rank $\tau$, which reports failure if no codeword lies within rank distance $\tau$ of the received vector. For an error of rank weight $t \leqslant \tau$, it suffices to enumerate $\mathbb{F}_{q}$-subspaces on at most
\begin{equation}\label{eq:dec-groups}
 t_{0} + (h_{0} - 1)\lfloor(t - t_{0})/\delta\rfloor
\end{equation}
repair groups for some $0 \leqslant t_{0} \leqslant t$. For fixed $q, R, h_{0}, \tau$, the decoder runs in time $\operatorname{poly}(n, m)$ over $\mathbb{F}_{q}$.
\end{theorem}

\begin{proof}
Consider first the case $\operatorname{rank}_{\mathbb{F}_{q^{m}}}(H_{e}) = t$. Pick $t$ linearly independent rows of $H_{e}$ and let $I_{0}$ be the set of repair groups in which they occur; then $|I_{0}| \leqslant t$ and the block matrix $B_{I_{0}}$ formed from $B_{i}$ ($i \in I_{0}$) has rank $t$. Enumerate all $t$-dimensional $\mathbb{F}_{q}$-subspaces of $\mathbb{F}_{q}^{|I_{0}|R}$. For a basis matrix $D$ of each candidate subspace, solve the $\mathbb{F}_{q^{m}}$-linear system
\begin{equation}\label{eq:loc-solve}
 \operatorname{diag}(H_{i} : i \in I_{0})\, D\xi = (H_{i}e_{i})_{i \in I_{0}}.
\end{equation}
When $D$ spans the column space of $B_{I_{0}}$, we have $D = B_{I_{0}}U$ for some $U \in \operatorname{GL}_{t}(\mathbb{F}_{q})$. The coefficient matrix in \eqref{eq:loc-solve} then has full column rank $t$, and its unique solution $\xi = U^{-1}\beta$ has entries spanning the same $\mathbb{F}_{q}$-subspace of $\mathbb{F}_{q^{m}}$ as the entries of $e$.

Suppose instead that $\operatorname{rank}_{\mathbb{F}_{q^{m}}}(H_{e}) < t$. By Lemma~\ref{lem:recover-error}, deleting at most $h_{0} - 1$ repair groups lowers the error rank on the remaining groups by at least $\delta$. Since the preserved minors of Lemma~\ref{lem:zero-group} hold on every subcollection of groups, we repeat this step until the restricted error has some rank $t_{0} \geqslant 0$ whose local syndrome matrix has full rank $t_{0}$ (with $t_{0} = 0$ if the error vanishes outside the deleted set). The union $I_{*}$ of all deleted groups satisfies
\begin{equation}\label{eq:istar-bound}
 |I_{*}| \leqslant (h_{0} - 1)\lfloor(t - t_{0})/\delta\rfloor.
\end{equation}
By the first case, the error-value space $V \subseteq \mathbb{F}_{q^{m}}$ outside $I_{*}$ is recovered from a set $I_{0}$ disjoint from $I_{*}$ with $|I_{0}| \leqslant t_{0}$ (taking $V = 0$ when $t_{0} = 0$). Combining this with \eqref{eq:istar-bound} yields \eqref{eq:dec-groups}.

Let $v_{1}, \ldots, v_{t_{0}}$ be an $\mathbb{F}_{q}$-basis of $V$. For each $0 \leqslant s \leqslant \tau - t_{0}$ and each $s$-dimensional $\mathbb{F}_{q}$-subspace on $I_{*}$ with basis matrix $D_{*}$ (extended by zeros outside $I_{*}$), solve the full parity-check equations over $\mathbb{F}_{q}$ for an error of the form
\begin{equation}\label{eq:full-solve}
 e = D_{*}\xi + \sum_{j = 1}^{t_{0}} v_{j} u_{j}, \qquad
 \xi \in \mathbb{F}_{q^{m}}^{s}, \quad u_{j} \in \mathbb{F}_{q}^{n}.
\end{equation}
Every vector of the form \eqref{eq:full-solve} has rank weight at most $s + t_{0} \leqslant \tau$, so by $2\tau < d^{*}$ at most one codeword can match the received syndromes. Conversely, choosing a basis of the true error values modulo $V$ expresses the true error in the form \eqref{eq:full-solve}. Because $|I_{0} \cup I_{*}| \leqslant h_{0}\tau$, the number of pairs $(I_{0}, I_{*})$ is polynomial in $\ell$, the number of subspace choices per pair is bounded in terms of $q, R, h_{0}, \tau$, and each linear solve over $\mathbb{F}_{q}$ takes time $\operatorname{poly}(n, m)$.
\end{proof}

\section{Arithmetic in the binary tower basis}\label{sec:bench}

We implemented the codes of Corollary~\ref{cor:sharp} over $\mathbb{F}_{256}$ at $h = 8, 15, 22$, corresponding to the three codes $[63, 47, 10]$, $[119, 95, 10]$, and $[175, 143, 10]$ with $c = 7$. On the degree-$64$ evaluation points we also benchmarked $c = 14, 17$ and the double-erasure code $[63, 39, 11]$. Labels such as Exp-A through Exp-H below match the benchmark suites archived in the ancillary files.

\subsection{Experimental conditions}\label{subsec:exp-cond}

All measurements were collected on an AMD Ryzen~5 5600H running Ubuntu under WSL2 and compiled with GCC~11.4.0, with single-thread runs pinned to logical CPU~2. Each benchmark executed a 50~ms warmup followed by $11$ interleaved 500~ms timing windows per implementation, from which we report medians and within-experiment throughput ratios. Throughput is normalized by payload size ($8$, $15$, and $22$ bytes per symbol at $m = 64, 120, 176$, while standard-basis storage uses $8$, $16$, and $24$ bytes), and logical read throughput uses the same byte counts.

To multiply by a local coefficient in $\mathbb{F}_{256}$, the tower implementation represents each $\mathbb{F}_{256}$-coordinate as a byte, splits it into two four-bit nibbles, and evaluates table lookups on $32$ bytes at a time via the AVX2 instruction \texttt{VPSHUFB}. The standard-basis baseline accumulates carryless products from \texttt{VPCLMULQDQ} before modular reduction, using three limb products at $m = 120$ and six at $m = 176$.

An explicit field isomorphism verified bitwise equivalence between the two representations on $133$ valid and $133$ corrupted stripes per code. Erasing every coordinate in turn checked $133\cdot 63 = 8\,379$, $133\cdot 119 = 15\,827$, and $133\cdot 175 = 23\,275$ single-erasure patterns; for double erasures we likewise verified every pair of positions within each group across all $133$ stripes.

\subsection{Repair and the choice of storage basis}\label{subsec:exp-repair}

\begin{figure}[!htbp]
\centering
\includegraphics[width=\linewidth]{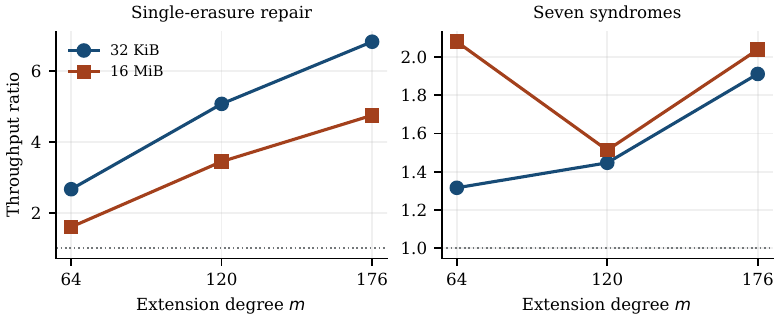}
\caption{Native tower throughput divided by standard-basis hardware throughput for the same code in each extension. Left: single-erasure output. Right: seven global syndrome outputs.}
\label{fig:scaling}
\end{figure}

In single-erasure repair (Exp-E1), increasing $m$ had little effect on the $\mathbb{F}_{256}$-arithmetic throughput, which stayed between $4.20$ and $4.81$~GB/s at 32~KiB. Over the same extensions, standard-basis hardware arithmetic slowed from $1.581$ to $0.949$ and then $0.615$~GB/s, giving tower-to-hardware ratios of $2.66$, $5.07$, and $6.83$ at 32~KiB and $1.60$, $3.44$, and $4.75$ at 16~MiB (Figure~\ref{fig:scaling}).

In a dedicated degree-$64$ cache sweep (Exp-B), keeping the byte tables resident in registers raised 32~KiB throughput to $5.04$--$5.06$~GB/s, or $2.75$ times the hardware rate. For double erasures in the $[63, 39, 11]$ code (Exp-G), precomputing $- H_{I}^{-1}H_{J}$ allowed both erased symbols to be recovered in a single pass over the five surviving symbols, achieving tower-to-hardware ratios of $1.52$--$1.71$ across working-set sizes of 32~KiB, 256~KiB, and 16~MiB.

\begin{figure}[!htbp]
\centering
\includegraphics[width=\linewidth]{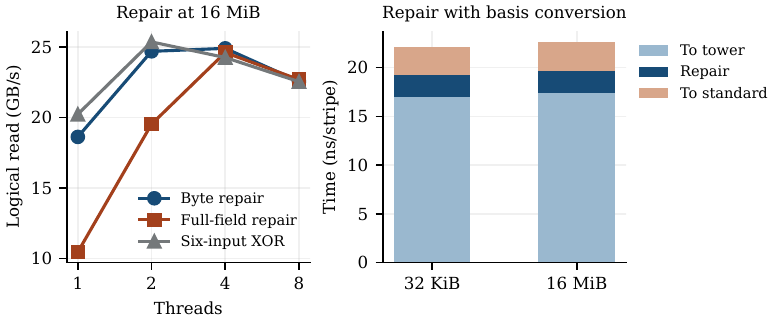}
\caption{Degree-$64$ repair. Left: logical read throughput with one to eight threads (Exp-C). Right: the three stages of repair with basis conversion (Exp-D), in time per stripe.}
\label{fig:threads}
\end{figure}

In the multithreaded degree-$64$ sweep at 16~MiB (Exp-C), $\mathbb{F}_{256}$-based repair reached $24.70$~GB/s of logical read bandwidth with two threads, essentially matching the six-input XOR reference ($25.37$~GB/s), whereas full-field arithmetic needed four threads to reach $24.61$~GB/s.

These speedups rely on storing stripes natively in the tower basis. When Exp-D instead started from standard-basis storage, converted the surviving symbols to the tower basis, and converted the repaired symbol back, the two basis conversions accounted for $89.3\%$ of runtime at 32~KiB and $89.5\%$ at 16~MiB (Figure~\ref{fig:threads}), making repair $4.95$--$5.04$ times slower than operating directly in the standard basis.

\subsection{Syndromes and reuse across exponents}\label{subsec:exp-syndrome}

Within each group, all partial sums $P_{i, \rho}$ read the same input bytes, so each byte is split into its two four-bit indices once and accumulated into every required residue in a single pass using 8~KiB of tables. After the adjustments of Section~\ref{subsec:tower}, each global syndrome is evaluated by Horner's rule. At $m = 64$, the multiplication matrices for $\gamma^{[e]}$ ($1 \leqslant e \leqslant 7$) have $2, 4, 12, 17, 22, 44, 58$ entries outside $\{0, 1\}$; in Exp-A we applied the sparse matrices for $e \leqslant 5$ and Karatsuba multiplication for $e = 6, 7$.

For native tower inputs in Exp-A, syndrome throughput was $1.63$--$2.41$ times that of converting to the standard basis before calling the hardware multiplier, $2.37$--$2.53$ times that of a 1~MiB combined lookup table, and $1.20$--$1.79$ times that of native standard-basis evaluation. Across $m = 64, 120, 176$ in Exp-E2, the tower-to-hardware ratios were $1.32$, $1.45$, and $1.91$ at 32~KiB, and $2.08$, $1.51$, and $2.04$ at 16~MiB.

\begin{figure}[!htbp]
\centering
\includegraphics[width=\linewidth]{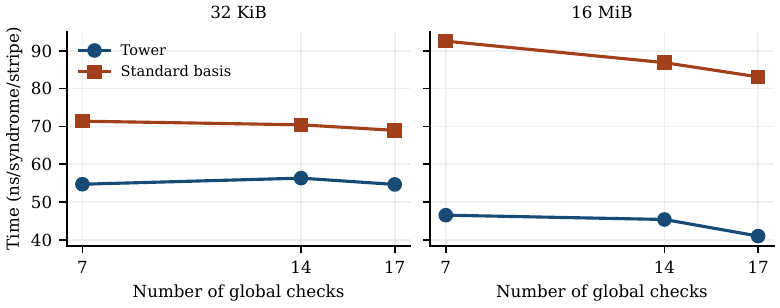}
\caption{Time per syndrome on the degree-$64$ points as the number of appended checks grows (Exp-F), dividing per-stripe time by the number of global syndromes.}
\label{fig:reuse}
\end{figure}

In Exp-F we fixed the $63$ evaluation points and varied $c \in \{7, 14, 17\}$, giving $[63, 47, 10]$, $[63, 40, 18]$, and $[63, 37, 21]$. Because exponents $9, \ldots, 15$ and $17, 18, 19$ repeat the same seven residues modulo $8$, the group sums $P_{i, \rho}$ always require $9\cdot 7\cdot 6\cdot 8 = 3024$ nontrivial byte products per stripe across all three rates, whereas direct standard-basis evaluation needs $63c \in \{441, 882, 1071\}$ full-field products. At 16~MiB, the amortized time per stripe and syndrome fell from $46.5$~ns to $41.0$~ns (an $11.9\%$ drop), reaching $1.92$--$2.03$ times the hardware rate (Figure~\ref{fig:reuse}).

\subsection{Systematic encoding}\label{subsec:exp-encode}

For systematic encoding of the $[63, 47, 10]$ code, we first eliminate the nine local parity symbols and place six of the remaining seven global parity positions in the first repair group. Since $\beta_{1} = 1$, those six columns have entries in $\mathbb{F}_{256}$, leaving a $7 \times 7$ invertible system
\[
 [A \mid a_{7}]p = S, \qquad A \in \mathbb{F}_{256}^{7\times 6}.
\]
Row reduction over $\mathbb{F}_{256}$ gives $U \in \operatorname{GL}_{7}(\mathbb{F}_{256})$ with $UA = \binom{I_{6}}{0}$. Setting $z = US$ and $d = Ua_{7}$, the last row reads $d_{7}p_{7} = z_{7}$ with $d_{7} \neq 0$, and back-substitution yields
\[
 p_{7} = d_{7}^{-1}z_{7}, \qquad
 p_{i} = z_{i} + (d_{i}/d_{7})z_{7} \qquad (1 \leqslant i \leqslant 6).
\]
Because $U$ has $42$ entries outside $\{0, 1\}$, computing $US$ costs $42\cdot 8 = 336$ nontrivial byte products, and the remaining seven products in $\mathbb{F}_{2^{64}}$ all share the common factor $z_{7}$; by contrast, multiplying directly by the dense $7 \times 7$ inverse requires $49$ products in $\mathbb{F}_{2^{64}}$.

\begin{table}[!htbp]
\centering\small
\caption{Median systematic encoding throughput in GB/s (Exp-H), producing all $16$ parity symbols from the same $47$ information positions.}
\label{tab:encoding}
\begin{tabular}{@{}lrr@{}}
\toprule
Implementation & 32~KiB & 16~MiB \\
\midrule
Dense tower, rebuilt tables & $0.034$ & $0.035$ \\
Dense tower, reused tables & $0.227$ & $0.226$ \\
Factored tower, reused tables & $0.352$ & $0.346$ \\
Standard basis, hardware & $0.356$ & $0.329$ \\
\bottomrule
\end{tabular}
\end{table}

All four encoders produced identical $16$-symbol parity vectors on each of the $133$ test stripes. Reusing the six local tables accounted for most of the gain over the unoptimized tower baseline (speedups of $6.76\times$ at 32~KiB and $6.43\times$ at 16~MiB), and factoring the $7 \times 7$ solve added another $1.55\times$ and $1.53\times$, for overall speedups of $10.49\times$ and $9.84\times$. Compared against the hardware standard-basis encoder, the factored tower encoder reached $98.9\%$ at 32~KiB and $105.1\%$ at 16~MiB (Table~\ref{tab:encoding}).

\section{Concluding remarks}\label{sec:conclusion}

The upper bound of Theorem~\ref{thm:subspace-converse} and the construction of Theorem~\ref{thm:tradeoff} match up to a constant factor whenever $m/b > aj$, where $j = \lfloor c/r\rfloor$. In the remaining range $j \geqslant 1$ and $1 \leqslant m/b \leqslant aj$, our construction yields $\Omega(q^{m/j})$ repair groups whereas Theorem~\ref{thm:subspace-converse} gives only $O(m q^{ab})$. It remains open whether $\ell_{\max}(b, m) = O(q^{m/j})$ throughout this regime, or whether a different choice of global parity checks can improve \eqref{eq:tradeoff-general}.

Even when Theorem~\ref{thm:subspace-converse} and Theorem~\ref{thm:tradeoff} agree in order, determining the exact leading constant in $\ell_{\max}(b, m) = \Theta_{q, R, r, c}(m q^{ab})$ remains open in general. For a single global parity check ($c = 1$) with $2 \leqslant r < R$, Theorem~\ref{thm:subspace-converse} shows that any collection of prescribed $[R, r, \delta]$ local MRD codes $\mathcal{L}_{1}, \ldots, \mathcal{L}_{\ell} \subseteq \mathbb{F}_{q^{b}}^{R}$ must satisfy
\[
 \sum_{i = 1}^{\ell} \dim_{\mathbb{F}_{q}}\bigl(\mathcal{L}_{i} \cap T^{R}\bigr) \leqslant m
 \qquad \text{for all } T \in \operatorname{Gr}_{\mathbb{F}_{q}}(\delta, \mathbb{F}_{q^{b}}).
\]
A natural question for future work is whether this system of linear inequalities is also sufficient once $m$ is sufficiently large in terms of $(q, R, r)$, with a deterministic polynomial-time construction of the global parity-check row for arbitrary prescribed local codes (without replicating or discarding repair groups). An affirmative answer would reduce $\ell_{\max}(b, m)$ for large $m$ to the corresponding integer linear program over $\mathbb{F}_{q^{b}}^{\times}$-orbits in $\operatorname{Gr}_{\mathbb{F}_{q}}(\delta, \mathbb{F}_{q^{b}})$ and pin down the exact leading constant at $c = 1$. A related direction is to characterize when a prescribed optimal code can be extended by adjoining further repair groups while preserving its existing parity-check block under $c \geqslant 1$ global parity checks.

A concrete finite question also remains from the $[63, 48, 9]$ example of Section~\ref{sec:intro}. With all local parity checks over $\mathbb{F}_{256}$, Proposition~\ref{prop:subfield-bound} requires $m \geqslant 72$, while Corollary~\ref{cor:non-gabidulin} provides an optimal code once $m/8 \geqslant 54$ ($m = 432$). By Theorem~\ref{thm:moore-small-b}, no code in the range $72 \leqslant m \leqslant 432$ with $8 \mid m$ can be contained in a generalized Gabidulin code of length $63$ and distance $9$. Determining the smallest admissible $m$ in this interval, and more generally the minimum extension degree whenever $R < b < 2R$, $c = jr > 0$, and $k > r$, is left for future work. For the parameters $R = b - 1$, $r = b - 2$, and $c = r$, analyzing the critical relative degree $h = m/b$ at which random global parity-check matrices over $\mathbb{F}_{q^{m}}$ succeed with positive probability, together with refined inclusion--exclusion bounds for finite instances such as $[63, 48, 9]$, is a natural approach to narrowing the gap between Proposition~\ref{prop:subfield-bound} and Corollary~\ref{cor:non-gabidulin}.

In Section~\ref{sec:log}, the restriction $r \leqslant R/2$ is used only to control the degrees of the minors of \eqref{eq:systematic-local}. Extending that degree analysis to $r > R/2$ would yield $\operatorname{poly}(n, m)$-time syndrome decoding at higher local code rates as well. Finally, in the benchmarks of Section~\ref{sec:bench}, converting between the standard and tower bases accounts for nearly $90\%$ of repair time when stripes are stored in the standard basis; repeating the comparison on hardware with GFNI support would clarify how much of that conversion overhead can be eliminated.

\section*{Acknowledgments}
The author thanks Junjie Huang for proposing the initial probabilistic interpolation approach to optimal codes with rank locality, and Chuangqiang Hu of Sun Yat-sen University for academic guidance and valuable discussions.

\section*{Statements and Declarations}
\noindent\textbf{Competing interests.}
The author declares no competing financial or non-financial interests.

\smallskip\noindent\textbf{Data and code availability.}
The ancillary files include the benchmark tables, timing audits, bitwise validation logs, the systematic-solve verification, and scripts for reproducing the figures and numerical verifications.

\smallskip\noindent\textbf{Lean formalization.}
A Lean~4 formalization snapshot covering a substantial part of the algebraic and coding-theoretic results of this paper and its companion, the connection between the constructed systematic parity-check map and the decoder, and explicit operation-count bounds for the direct and systematic decoders is included in the ancillary files under \texttt{anc/lean/}. It is not an end-to-end formalization of every algorithm and running-time assertion; the remaining gaps are documented in the included verification report. The snapshot was built from source in a fresh directory, and its axiom audit reports only the standard axioms.

\smallskip\noindent\textbf{Use of generative AI.}
Generative AI tools (ChatGPT/Codex and Gemini) assisted with exploring and checking arguments, drafting and revision, and preparing the finite-field verification and benchmark software. Generative AI tools also assisted in developing the Lean~4 formalization snapshot included in the ancillary files. The author takes full responsibility for all mathematical claims, computations, citations, and the final text.

\end{document}